\documentclass[aps,prd,notitlepage,tightenlines,nofootinbib,showpacs,superscriptaddress]{revtex4-2}

\usepackage{amsmath}
\usepackage{amssymb,amsthm}
\usepackage{mathtools}
\usepackage{mathrsfs}
\usepackage{relsize}
\usepackage{bm}
\usepackage{ulem}
\usepackage{epsfig,graphics,graphicx,color,xcolor}
\usepackage{soul} 
\usepackage{cancel} 
\usepackage{slashed}	
\usepackage{braket}

\usepackage{subfigure}
\usepackage{array}
\usepackage{ragged2e}
\usepackage{lineno}
\usepackage{natbib}
\usepackage{hyperref}
\hypersetup{colorlinks=true,linkcolor=red,anchorcolor=red,citecolor=orange, filecolor=brown,urlcolor=red,bookmarksnumbered=true,
pdfview=FitB
}
\graphicspath{ {image/} }
\usepackage{enumitem}

\colorlet{darkgreen}{green!50!black}
\colorlet{brightyellow}{yellow!75!red}
\colorlet{orange}{red!50!yellow}
\colorlet{darkgray}{gray!50!black}
\colorlet{darkblue}{blue!50!black}

\def\dd{{\mathrm{d}}}

\makeatletter
\newcommand*{\transpose}{%
  {\mathpalette\@transpose{}}%
}
\newcommand*{\@transpose}[2]{%
  \raisebox{\depth}{$\m@th#1\intercal$}%
}
\makeatother 



\begin{document}

\title{\textbf{Partonic entanglement within the proton}}

\author{Wenyu Zhang}
\affiliation{Department of Modern Physics, University of Science and Technology of China, Hefei 230026, China}

\author{Yiyu~Zhou}
\affiliation{Institute of Modern Physics, Chinese Academy of Sciences, Lanzhou, Gansu 730000, China}
\affiliation{University of Chinese Academy of Sciences, Beijing 100049, China}

\author{Yang Li}
\thanks{Corresponding author}
\affiliation{Department of Modern Physics, University of Science and Technology of China, Hefei 230026, China}
\affiliation{Anhui Center for Fundamental Sciences in Theoretical Physics, University of Science and Technology of China, Hefei 230026, China}

\author{Qun Wang}
\affiliation{Department of Modern Physics, University of Science and Technology of China, Hefei, Anhui 230026, China}
\affiliation{Anhui Center for Fundamental Sciences in Theoretical Physics, Hefei, 230026, China}
\affiliation{School of Mechanics and Physics, Anhui University of Science and Technology, Huainan, Anhui 232001, China}

\date{\today}

\begin{abstract}
We investigate partonic entanglement in the proton within a nonperturbative light-front Hamiltonian framework. Through partial traces and a single-parton extraction procedure, we construct the reduced density matrices of different partonic subsystems and relate the corresponding von Neumann entropies to the leading-twist T-even transverse momentum dependent parton distributions (TMDs) of the proton. Using proton light-front wave functions obtained within basis light-front quantization (BLFQ), we evaluate the quark and gluon entanglement entropies and their momentum-space distributions. The results reveal clear differences among the partonic subsystems, together with a moderate polarization dependence of the total entropies and nearly polarization-independent momentum-space profiles. We also clarify the distinction between parton-species and extracted single-parton entanglement and discuss the gauge structure of the partonic construction. These results establish a nonperturbative connection between quantum information measures and the conventional partonic description of the proton.
\end{abstract}

\maketitle

\section{Introduction}

Understanding how the rich structure of strongly interacting matter emerges from fundamental quarks and gluons is a central goal of modern nuclear and particle physics. Quantum chromodynamics (QCD) describes the fundamental strong interaction, yet its nonperturbative dynamics at hadronic scales generates a remarkably complex spectrum of bound states and emergent phenomena \cite{Gross:2022hyw,ParticleDataGroup:2024cfk}. Within this context, the proton serves as an ideal laboratory: despite being the quintessential stable hadron in nature, the mechanism by which its relativistic quark and gluon constituents organize into a composite system continues to challenge our understanding of strong-coupling dynamics. Deciphering this internal architecture is therefore essential for bridging the microscopic degrees of freedom of QCD with the observable spectrum and structure of hadronic matter.

Over the past several decades, significant progress has been achieved in probing this structure through high-energy scattering experiments, complemented by advances in lattice QCD and nonperturbative theoretical methods \cite{Gross:2022hyw}. Parton distribution functions, form factors, and generalized correlation functions now offer detailed, complementary insights into the longitudinal momentum, spin, and transverse spatial distributions of hadrons \cite{Boussarie:2023izj,Diehl:2003ny}. Nonetheless, these observables typically access specific projections or kinematic limits of the underlying hadronic wave function. Because the proton is inherently a relativistic quantum many-body system governed by strong correlations among its constituents, fully characterizing its state demands perspectives beyond conventional single-parton distributions. This imperative has driven an expanding synergy between quantum information science and high-energy physics \cite{Cloet:2019wre,Afik:2025ejh}. Within this paradigm, quantum entanglement serves as a rigorous diagnostic for quantifying how quantum correlations and information are distributed across internal degrees of freedom, providing a complementary lens through which to explore hadronic structure \cite{Horodecki:2009zz}.

From this perspective, a central challenge lies in elucidating how quantum information is organized within hadrons and deciphering what it unveils about their nonperturbative structure. In the case of the proton, this entails formulating a description of constituent correlations directly at the level of the hadronic quantum state, while simultaneously establishing how this quantum-information picture interfaces with the conventional partonic paradigm. Bridging this gap is an essential step toward establishing partonic entanglement as a rigorous framework for probing the quantum structure of hadrons \cite{Kharzeev:2021nzh}.

These open questions have spurred a rapidly growing body of work exploring quantum information aspects of hadrons across theoretical and phenomenological fronts. Foundational studies have investigated entanglement and information-theoretic quantities within high-energy and Regge scattering \cite{Liu:2018gae,Peschanski:2019yah,Cervera-Lierta:2017tdt}, holographic and string-inspired models \cite{Liu:2018gae,Liu:2022ohy,Liu:2022hto,Liu:2022qqf,Liu:2023zno,Dosch:2023bxj}, lower-dimensional gauge theories and many-body systems \cite{Liu:2022ohy,Liu:2022qqf,Ehlers:2022oal,Ehlers:2022oke,Grieninger:2023ufa,Florio:2023mzk,Florio:2025xup,Ozzello:2025tfu}, as well as in hadronic spin structure \cite{Beane:2019loz}, transverse-momentum fluctuations \cite{Feal:2020myr}, particle decays \cite{CarrascoMillan:2018ufj}, and fragmentation dynamics \cite{Benito-Calvino:2022kqa,Galvez-Viruet:2025rmy}. Directly addressing the internal structure of the proton, investigations in the valence and intermediate-$x$ regimes have focused on inter-quark and quark-gluon entanglement, spatial and spin-momentum correlations, two-parton density matrices, and light-front Hamiltonian approaches \cite{Dumitru:2022tud,Dumitru:2023qee,Dumitru:2023fih,Qian:2024fqf,Dumitru:2025bib,Kolbusz:2025vhh,Agrawal:2025yoe,Qian:2026aoh}. In parallel, an extensive program in the high-energy and small-$x$ domain has linked entropy and entanglement to parton distribution functions \cite{Kharzeev:2017qzs,Hagiwara:2017uaz,Ramos:2020kaj,Kharzeev:2021yyf,Boroun:2025oyo}, the Color Glass Condensate density matrix \cite{Armesto:2019mna,Duan:2023zke}, incomplete measurement protocols \cite{Duan:2020jkz}, hadron multiplicities \cite{Tu:2019ouv,Gotsman:2020bjc,Kharzeev:2021yyf,Levin:2024wtl,Kutak:2025tsx,Hentschinski:2025pyq}, rapidity evolution \cite{Kovner:2018rbf,Armesto:2019mna,Zhang:2021hra,Gursoy:2023hge,Hentschinski:2024gaa,Grieninger:2025wxg}, dynamical entropy generation \cite{Ramos:2025tge}, and parton cascades \cite{Datta:2024hpn,Gotsman:2020bjc,Levin:2024wtl,Kutak:2025syp,Kutak:2025awi,Kutak:2025tsx}. Concurrently, organizing principles based on maximal entropy and maximal entanglement have been examined in hadronic spectra \cite{Asadi:2022vbl,Asadi:2023bat,Hatta:2024lbw} and deep inelastic scattering (DIS) \cite{Hentschinski:2022rsa,Hentschinski:2023izh}. Experimental and phenomenological applications are likewise proliferating, spanning entropy extractions from DIS final states \cite{H1:2020zpd}, quantum-information diagnostics of collinear factorization \cite{Bloss:2025ywh}, spin-density-matrix formulations of diffractive and electron-ion processes \cite{Fucilla:2025kit,Qi:2025onf,Hatta:2025obw,Fucilla:2026mkg,Cheng:2025zaw}, and entanglement signatures in fragmentation \cite{Cao:2025qua}. Despite these substantial developments, a systematic, nonperturbative formulation of partonic entanglement grounded directly in microscopic hadronic wave functions, and establishing an explicit mapping onto conventional partonic observables, remains comparatively unexplored.

Toward this end, our previous work investigated partonic entanglement directly from nonperturbative quantum states in strongly coupled scalar field theory and heavy quarkonium, establishing an explicit connection with transverse-momentum-dependent parton distribution functions (TMDs) \cite{Zhang:2025ean,Zhang:2026pff}. Building upon these foundations, extending this formalism to spin-$1/2$ hadrons while incorporating dynamical gluon degrees of freedom constitutes a decisive next step. In this work, we focus on the proton, the prototypical spin-$1/2$ hadron and the benchmark system for nonperturbative QCD, for which rich experimental and phenomenological constraints exist. Utilizing nonperturbative light-front wave functions of the proton, we evaluate the reduced density matrices and entanglement entropies associated with different partonic subsystems. Furthermore, we establish their direct correspondence with proton TMDs, elucidating how partonic entanglement depends on hadron polarization as well as longitudinal and transverse momentum degrees of freedom.

The remainder of this paper is organized as follows. In Sec.~\ref{sec:formalism}, we introduce the light-front Fock representation of the proton, construct the partonic reduced density matrices, and establish their explicit relations to TMDs and entanglement entropies. 
 We further clarify the distinction between parton-species and single-parton entanglement.
 Section~\ref{sec:numerical_results} presents the numerical evaluation of these quantities using proton light-front wave functions (LFWFs) obtained within basis light-front quantization (BLFQ), with particular attention to their momentum and polarization dependencies. 
Section~\ref{sec:gauge_structure} discusses the gauge structure of partonic entanglement and explores a possible description of soft-gluon correlations through a coherent-state decoherence kernel.
Finally, a summary of our principal findings along with an outlook on future perspectives is provided in Sec.~\ref{sec:summary}.

\section{Formalism}\label{sec:formalism}

\subsection{Light-front Fock representation of the proton}
In light-front quantization, the proton state at fixed light-front time, $x^+ \equiv x^0+x^3$, can be expanded in terms of quark, antiquark, and gluon Fock components. Schematically, we write,
\begin{equation}\label{eqn:proton state vector}
    \ket{\psi(P,S)}=\ket{uud}_S+\ket{uudg}_S+\cdots,
\end{equation}
where the ellipsis denotes contributions from higher Fock sectors, $P$ is the proton momentum and $S$ labels the proton spin polarization. In the rest frame, the spin orientation is parametrized by the unit vector
\begin{equation}\label{eqn:spin vector}
    \vec S = (S_\perp^1,S_\perp^2,S^3) = (\sin\theta\cos\phi,\sin\theta\sin\phi,\cos\theta),
\end{equation}
where $\theta$ and $\phi$ denote the polar and azimuthal angles of the proton spin, respectively.

In light-cone gauge $A^+=0$, the three- and four-body Fock components retained in the present analysis can be written as,
\begin{equation}\label{eqn:uud Fock sector expansion}
    \ket{uud}_S=\frac{1}{2}\sum_{\substack{s_1,s_2,s_3, \\ c_1, c_2, c_3}}\int[\dd x_i\dd^2 k_{i\perp}]_3\psi_{s_1s_2s_3}(\{x_i,\vec k_{i\perp}\}_3;S) \frac{\epsilon^{c_1c_2c_3}}{\sqrt{6}}b^\dag_{s_1c_1u}(p_1)b^\dag_{s_2c_2u}(p_2)b^\dag_{s_3c_3d}(p_3)\ket{0},
\end{equation}
\begin{multline}\label{eqn:uudg Fock sector expansion}
    \ket{uudg}_S=\frac{1}{2}\sum_{\substack{s_1,s_2,s_3, \lambda, \\ c_1, c_2, c_3, c_4}}\int[\dd x_i\dd^2 k_{i\perp}]_4\Big(\mathcal C_+^{c_1c_2c_3c_4}\psi_{s_1s_2s_3\lambda}^+(\{x_i,\vec k_{i\perp}\}_4;S)  + \mathcal C_-^{c_1c_2c_3c_4}\psi_{s_1s_2s_3\lambda}^-(\{x_i,\vec k_{i\perp}\}_4;S)\Big)  \\
    \times b^\dag_{s_1c_1u}(p_1)b^\dag_{s_2c_2u}(p_2)b^\dag_{s_3c_3d}(p_3)a^\dag_{\lambda c_4}(p_4)\ket{0}.
\end{multline}
Here, the factor $1/2$ accounts for the symmetry factor for the two identical $u$ quarks, and $\psi$ represents the proton LFWF in the corresponding Fock sector. The kinematical variables are the longitudinal momentum fractions $x_i=p_i^+/P^+$ and the relative transverse momenta $\vec k_{i\perp}=\vec p_{i\perp}-x_i\vec P_\perp$, subject to the internal constraints $\sum_i x_i = 1$, and $\sum_i \vec k_{i\perp} = 0$. The indices $i=1,2$ correspond to the two valence $u$ quarks, while $i=3$ and $4$ label the $d$ quark and the gluon, respectively. The quark spin projections are denoted by $s_i$, the gluon physical helicity by $\lambda = \pm 1$, and color indices by $c_i$ (with $c_{1,2,3} = 1, 2, 3$ in the fundamental representation and $c_4 = 1, \dots, 8$ in the adjoint representation).  
The creation and annihilation operators satisfy the standard equal-$x^+$ canonical (anti)commutation relations:
\begin{align}
    \{b_{scf}(p),b^\dag_{s'c'f'}(p')\} = \{d_{scf}(p),d^\dag_{s'c'f'}(p')\} =\,& 2p^+(2\pi)^3\delta^3(p-p')\delta_{ss'}\delta_{cc'}\delta_{ff'}, \\
    [a_{\lambda c}(p),a^\dag_{\lambda'c'}(p')] =\,& 2p^+(2\pi)^3\delta^3(p-p')\delta_{\lambda\lambda'}\delta_{cc'}.
\end{align}
At $x^+ = 0$, the corresponding field operators are decomposed in terms of these mode operators as
\begin{align}
    q_{cf}(x) =\,& \sum_s\int\frac{\dd^3p}{(2\pi)^32p^+}\Big\{b_{scf}(p)u_s(p)e^{-ip\cdot x} +  d^\dag_{scf}(p)v_s(p)e^{ip\cdot x}\Big\}\Big|_{x^+=0}, \\
    \vec A_{\perp c}(x) =\,& \sum_\lambda\int\frac{\dd^3p}{(2\pi)^32p^+}\Big\{a_{\lambda c}(p)\vec \epsilon_{\perp\lambda}(p)e^{-ip\cdot x}+a^\dag_{\lambda c}(p)\vec\epsilon^{*}_{\perp\lambda}(p)e^{ip\cdot x}\Big\}\Big|_{x^+=0},
\end{align}
where $b^\dagger$ and $d^\dagger$ create quarks and antiquarks, respectively, $u_s$ and $v_s$ are light-front Dirac spinors, and $\vec \epsilon_{\perp\lambda}$ is the transverse gluon polarization vector.

In the four-body $\ket{uudg}$ sector, color confinement allows two linearly independent color singlets. The state is decomposed into the two corresponding color configurations with wave functions $\psi^+$ and $\psi^-$, which are symmetric and antisymmetric, respectively, under the permutation of the two identical $u$ quarks in spin-momentum space. The explicit color tensors are given by
\begin{equation}
    \mathcal C_+^{c_1c_2c_3c_4}=\frac{1}{\sqrt{8}}\epsilon^{c_1c_2m}(T^{c_4})_{mc_3},\qquad \mathcal C_-^{c_1c_2c_3c_4}=\frac{1}{\sqrt{24}}\big[\epsilon^{c_1c_3m}(T^{c_4})_{mc_2}+\epsilon^{c_2c_3m}(T^{c_4})_{mc_1}\big],
\end{equation}
where $T^a=\lambda_a/2$, with $\lambda_a$ being the Gell-Mann matrices in the fundamental representation. Under permutation of the $u$-quark color indices ($c_1 \leftrightarrow c_2$), $\mathcal C_+$ is antisymmetric while $\mathcal C_-$ is symmetric. Coupling $\mathcal C_\pm$ with their counterpart spin-momentum wave functions $\psi^\pm$ guarantees the overall Fermi-Dirac antisymmetry for the identical $u$ quarks.

\subsection{Parton reduced density matrices and TMD correlators}\label{sec:parton density matrix}

 To characterize quantum entanglement among the constituents of the proton, we organize the light-cone-gauge Fock space into subsystems associated with different parton species,
\begin{equation}
    \mathcal{H}=\mathcal{H}_u\otimes\mathcal{H}_d\otimes\mathcal{H}_g,
\end{equation}
where $\mathcal{H}_u$, $\mathcal{H}_d$, and $\mathcal{H}_g$ denote the Hilbert spaces associated with $u$ quarks, $d$ quarks, and gluons, respectively. In this work, we analyze the proton state within two truncation schemes introduced in the preceding subsection: the minimal valence three-body truncation, $\ket{\psi}=\ket{uud}$, and the extended four-body truncation, $\ket{\psi}=\ket{uud}+\ket{uudg}$, which incorporates a dynamical gluon. Consequently, we evaluate the $d$-quark reduced density matrix in both truncations and the gluon reduced density matrix in the four-body truncation.

For a normalized, pure proton state $\ket{\Psi}$, the corresponding density matrix is given by
\begin{equation}
    \rho= |\Psi\rangle\langle\Psi|.
\end{equation}
The reduced density matrix of a given parton species is obtained by tracing over all other species,
\begin{equation}\label{eqn:reduced matrix}
    \rho_i=\mathrm{Tr}_{j\neq i}\ket{\Psi}\bra{\Psi},
    \qquad i,j\in\{u,d,g\}.
\end{equation}
Because plane-wave momentum eigenstates $\ket{\psi(P,S)}$ are improper states subject to the standard Dirac-$\delta$ normalization, constructing a normalizable physical state requires superposing them into a center-of-mass (c.m.) wave packet, following Ref.~\cite{Zhang:2025ean}:
\begin{equation}
    \ket{\Psi} = \int \dd^3P \, \Psi(P) \ket{\psi(P,S)}.
\end{equation}
Owing to the kinematic nature of light-front boosts, the transverse and longitudinal boosts form a kinematical subgroup that cleanly decouples the overall c.m.\ motion from the internal dynamics. Consequently, the functional form of the intrinsic LFWFs $\psi(\{x_i, \vec{k}_{i\perp}\})$ is completely independent of the specific profile chosen for the c.m.\ wave packet \cite{Susskind:1967rg,Kogut:1972di}. For concrete calculations, we adopt a Gaussian packet of width $\sigma$,
\begin{equation}
    \Psi(P) = \mathcal{N}\sqrt{2P^+} \exp\left\{ -\frac{(P^+ - P_0^+)^2+(\vec P_\perp-\vec P_{0_\perp})^2}{2\sigma^2} \right\},
\end{equation}
where $\mathcal{N}$ is the normalization factor and $P_0$ represents the average (central) momentum of the proton wave packet.

We consider the narrow wave packet limit (NWL), $\sigma \to 0$, wherein the momentum probability distribution of the Gaussian wave packet approaches a Dirac-$\delta$ function centered at $P_0$. In this limit, the total momentum of the internal partons is constrained to match the central proton momentum $P_0$.  Upon tracing over the remaining parton species, momentum conservation requires the total momentum of the retained subsystem to coincide between the bra and ket states. Since each retained Fock sector contains exactly one $d$ quark, its reduced density matrix becomes diagonal in momentum space. Furthermore, because the physical proton is a color singlet, global $\mathrm{SU}(3)_c$ color symmetry dictates that any single-quark reduced color density matrix is proportional to the identity in the fundamental representation. The $d$ quark reduced density matrix can therefore be expressed as
\begin{equation}\label{eqn:quark reduced density matrix}
    \rho_d^S=\sum_{s,s'}\int\frac{\dd x}{2x}\int\dd^2  k_\perp\frac{\varrho^d_{s's}(x,\vec k_\perp;S)}{P_0^+V} \frac{1}{3}\sum_{c} |p,s',c\rangle\langle p,s,c|,
\end{equation}
where $\ket{p,s,c} = b_{scd}^\dag(p)\ket{0}$. Here, $x = p^+/P_0^+$ is the longitudinal momentum fraction, $\vec k_\perp = \vec p_\perp - x \vec P_{0\perp}$ is the relative transverse momentum, and $V = L L_\perp^2$ denotes the spatial volume introduced via box normalization, which serves as an infrared regulator, with $L$ and $L_\perp$ denoting the longitudinal and transverse box lengths, respectively. At fixed relative momentum $(x, \vec k_\perp)$, the matrix elements $[\varrho^d]_{s's} \equiv \varrho^d_{s's}(x,\vec k_\perp; S)$ constitute the $d$ quark spin density matrix.
The $d$ quark spin density matrix can equivalently be written in terms of quark-quark correlators as,
\begin{equation}\label{eqn:quark spin density matrix TMD version}
    \varrho^d=\frac{1}{2}
    \begin{pmatrix}
        \Phi^{[\gamma^+]}_{d} + \Phi^{[\gamma^+\gamma_5]}_{d}  & \Phi^{[i\sigma^{1+}\gamma_5]}_{d} - i\Phi^{[i\sigma^{2+}\gamma_5]}_{d}  \\
        \Phi^{[i\sigma^{1+}\gamma_5]}_{d} + i\Phi^{[i\sigma^{2+}\gamma_5]}_{d}  & \Phi^{[\gamma^+]}_{d} - \Phi^{[\gamma^+\gamma_5]}_{d} 
    \end{pmatrix}.
\end{equation}

The conventional gauge-invariant quark-quark correlators entering the leading-twist TMD parametrization are defined as
 \cite{Bacchetta:2006tn,Goeke:2005hb,Meissner:2009ww},
\begin{equation}\label{eqn:quark_correlator}
    \Phi^{[\Gamma]}_{d}(x,\vec{k}_{\perp};S)=\frac{1}{2}\int\frac{\dd z^-\dd^2z_{\perp}}{2(2\pi)^3}e^{ik\cdot z}\langle\psi(P,S)|\bar{q}_{cd}(0)\Gamma\mathcal{W}_{cc'}(0, z) q_{c'd}(z)|\psi(P,S)\rangle\Big|_{z^+ = 0},
\end{equation}
where $k^+ = x P_0^+$, and $\mathcal{W}_{cc'}(0, z)$ denotes the fundamental-representation gauge link required for a color-gauge-invariant bilocal quark operator~\cite{Buffing:2011mj,Buffing:2013dxa,Buffing:2013kca,Bacchetta:2020vty,Bacchetta:2024fci}. 
 Performing the direct partial trace over the spectator Fock states in Eq.~\eqref{eqn:reduced matrix} in the light-cone gauge leads to the correlator without an additional Wilson-line operator, corresponding to $\mathcal{W}_{cc'}(0,z)\to\delta_{cc'}$ in the above definition.
 
 For the remainder of the calculation, $\Phi_d^{[\Gamma]}$ denotes the gauge-link-free correlator obtained in this way; the associated gauge structure is discussed in Sec.~\ref{sec:gauge_structure}. The correlator associated with the $d$ quark reduced density matrix thus takes the form,
\begin{equation}
\Phi_d^{[\Gamma]}(x, \vec{k}_\perp; S) = \sum_{s, s'} \frac{\bar{u}_{s'}(p) \Gamma u_s(p)}{2p^+} \varrho_{ss'}^d(x, \vec{k}_\perp; S), \label{eq:17}
\end{equation}
establishing a one-to-one correspondence between the matrix elements of the $d$ quark spin density matrix and the intrinsic quark-quark correlators.

We next consider the gluon reduced density matrix, which becomes nontrivial in the four-body truncation. Since zero modes are not included, the interference terms between the $|uud\rangle$ and $|uudg\rangle$ sectors vanish after tracing over the quark degrees of freedom. The gluon reduced density matrix is therefore block diagonal between the zero-gluon and one-gluon sectors. In the NWL, the one-gluon block is also diagonal in momentum and color space,
\begin{equation}\label{eqn:gluon reduced density matrix}
    \rho_g^S=I_{uud}\ket{0}\bra{0}+\sum_{\lambda,\lambda'}\int\frac{\dd x}{2x}\int\dd^2  k_\perp\frac{\varrho^g_{\lambda'\lambda}(x,\vec k_\perp;S)}{P_0^+V}\times\frac{1}{8}\sum_{c}\ket{p,\lambda',c}\bra{p,\lambda,c},
\end{equation}
where $\ket{p,\lambda,c}=a^\dag_{\lambda c}(p)\ket{0}$. Here, $I_{uud}$ denotes the probability of finding the proton in the $\ket{uud}$ sector, while $[\varrho^g]_{\lambda'\lambda}\equiv\varrho^g_{\lambda'\lambda}$ is the gluon polarization density matrix at fixed relative momentum.

For fixed $(x,\vec k_\perp)$, the gluon polarization density matrix can be expressed in terms of the gluon-gluon correlators,
\begin{equation}\label{eqn:gluon polarization density matrix TMD version}
    \varrho^g=\frac{1}{2}\begin{pmatrix}
        \Phi^{[11]}_g+\Phi^{[22]}_g+i(\Phi^{[12]}_g-\Phi^{[21]}_g) & \Phi^{[22]}_g-\Phi^{[11]}_g+i(\Phi^{[12]}_g+\Phi^{[21]}_g) \\
        \Phi^{[22]}_g-\Phi^{[11]}_g-i(\Phi^{[12]}_g+\Phi^{[21]}_g) & \Phi^{[11]}_g+\Phi^{[22]}_g-i(\Phi^{[12]}_g-\Phi^{[21]}_g) \\
    \end{pmatrix}.
\end{equation}
The conventional gauge-invariant gluon-gluon correlators are defined as \cite{Mulders:2000sh,Meissner:2007rx},
\begin{equation}\label{eqn:gluon_correlator}
    \Phi^{[ij]}_g(x,\vec k_\perp;S)=\frac{1}{k^+}\int\frac{\dd z^-\dd^2z_{\perp}}{2(2\pi)^3}e^{ikz}\langle\psi(P,S)|F^{+j}_c(0)\mathcal W_{cc'}(0, z)F^{+i}_{c'}(z)|\psi(P,S)\rangle\Big|_{z^+ = 0},
\end{equation}
where $k^+=xP_0^+$. In the light-cone gauge $A^+=0$, the relevant component of the field-strength tensor reduces to,
\begin{equation}
    F^{+i}_c(z)=\partial^+ A_c^i.
\end{equation}

 In the gluon sector, the gauge-invariant correlator~\eqref{eqn:gluon_correlator} requires an adjoint gauge link $\mathcal{W}_{cc'}(0,z)$ connecting the field-strength tensors. As in the quark case, the partial-trace construction generates no additional Wilson-line operator, corresponding to $\mathcal{W}_{cc'}(0,z)\to\delta_{cc'}$. In what follows, $\Phi_g^{[ij]}$ denotes the resulting gauge-link-free correlator, which is given by
\begin{equation}
\Phi_g^{[ij]}(x, \vec{k}_\perp; S) = \sum_{\lambda, \lambda'} \epsilon_{\lambda'}^{j*} \epsilon_\lambda^i \, \varrho_{\lambda\lambda'}^g(x, \vec{k}_\perp; S), \label{eq:22}
\end{equation}
relating the gluon polarization density matrix directly to the corresponding gluon-gluon correlators.
The detailed LFWF representations of the reduced density matrices are presented in Appendix~\ref{sec:appendix 1}.

However, for $u$ quarks, the retained subsystem consists of two identical fermions. In the three-body truncation, this subsystem is complementary to the $d$ quark and therefore has the same entanglement entropy. In general, its reduced density matrix remains off-diagonal in the individual quark momenta even in the NWL, since momentum conservation fixes only their sum. In the four-body sector, the two distinct color configurations are associated with different spin-momentum structures, generally preventing the factorization of color and spin-momentum degrees of freedom. The resulting two-particle reduced density matrix cannot, in general, be reconstructed from ordinary one-body quark-quark correlators, and evaluating its entropy requires diagonalizing an extremely high-dimensional kernel even within the present truncations, potentially involving additional infrared structure. These difficulties become more pronounced with the inclusion of higher Fock sectors~\cite{Brodsky:1997de,Vary:2009gt,Hiller:2016itl,Vary:2025yqo}. A separate construction for the reduced density matrix and entropy of a single $u$ quark is discussed in Sec.~\ref{sec:single_u_quark}.

\subsection{$d$ quark entanglement}
For a spin-$1/2$ hadron, the leading-twist decomposition of the quark-quark correlators for a given quark flavor $q$ is \cite{Bacchetta:2006tn,Goeke:2005hb,Meissner:2009ww},
\begin{align}
    \Phi^{[\gamma^+]}_q(x,\vec k_\perp; S) = \,& f_1^q(x,\vec k_\perp)-\frac{\epsilon^{ij}_\perp k^i_\perp S_\perp^j}{M}f_{1T}^{q\perp}(x,\vec k_\perp), \label{eqn:quark TMD1} \\
    \Phi^{[\gamma^+\gamma^5]}_q(x,\vec k_\perp; S) =\,& S^3g_{1L}^q(x,\vec k_\perp)+\frac{k^i_\perp S_\perp^i}{M}g_{1T}^q(x,\vec k_\perp),\label{eqn:quark TMD2} \\
    \Phi^{[i\sigma^{j+}\gamma^5]}_q(x,\vec k_\perp; S) =\,& S_\perp^jh_1^q(x,\vec k_\perp)+S^3\frac{k^j_\perp}{M}h^{q\perp}_{1L}(x,\vec k_\perp) 
    +S_\perp^i\frac{2k^i_\perp k^j_\perp-\vec k_\perp^2\delta^{ij}}{2M^2}h^{q\perp}_{1T}(x,\vec k_\perp)+\frac{\epsilon^{ji}_\perp k^i_\perp}{M}h^{q\perp}_1(x,\vec k_\perp), \label{eqn:quark TMD3}
\end{align}
where the convention $\epsilon_\perp^{12}=1$ is adopted and $M$ denotes the proton mass. Among the eight leading-twist quark TMDs, $f_{1T}^{q\perp}$ and $h_1^{q\perp}$ are time-reversal-odd ($T$-odd) Sivers and Boer-Mulders functions, respectively~\cite{Sivers:1989cc,Boer:1997nt,Bacchetta:2006tn}. 
 For the gauge-link-free correlators considered here, the $T$-odd contributions vanish, so that only the six $T$-even quark TMDs enter Eq.~\eqref{eqn:d quark entropy}.

From the block diagonal form of the $d$ quark reduced density matrix (\ref{eqn:quark reduced density matrix}), the entanglement entropy between the $d$ quark and the remaining partonic degrees of freedom is given by,
\begin{equation}\label{eqn:d quark entropy}
    S_d(S)=\operatorname{log}\bigg(\frac{3P_0^+V}{8\pi^3}\bigg)-\sum_{a=1}^{2}\int_0^1dx\int d^2  k_{\perp}
    \lambda_a^d(x,\vec k_{\perp};S)\operatorname{log}\lambda_a^d(x,\vec k_{\perp};S),
\end{equation}
where $\lambda_a^d(x,\vec k_{\perp};S)$ with $a=1,2$ are the two eigenvalues of the $d$ quark spin density matrix (\ref{eqn:quark spin density matrix TMD version}), 
\begin{equation}\label{eqn:d quark eigenvalues}
    \lambda_{1,2}^d(x,\vec k_{\perp};S)=\frac{1}{2}\bigg[\Phi^{[\gamma^+]}_{d}\pm\sqrt{\Big(\Phi^{[\gamma^+\gamma^5]}_{d}\Big)^2+\Big(\Phi^{[i\sigma^{1+}\gamma^5]}_{d}\Big)^2+\Big(\Phi^{[i\sigma^{2+}\gamma^5]}_{d}\Big)^2}\bigg].
\end{equation}
Eqs.~(\ref{eqn:d quark entropy}--\ref{eqn:d quark eigenvalues}) therefore provide a direct relation between the $d$ quark entanglement entropy and the leading-twist $d$ quark TMDs of the proton. As introduced above, $V=L_\perp^2L$ is the spatial volume in the box regularization, which reflects the finite momentum resolution used to define the continuous variable entanglement entropy. In particular, the boost invariant quantity $P_0^+L$ is proportional to $\delta x^{-1}$, where $\delta x$ is the resolution of the longitudinal momentum fraction. Similarly, $L_\perp$ is proportional to $\delta k_\perp^{-1}$, with $\delta k_\perp$ being the resolution of the transverse momentum.

The entanglement entropy generally depends on the proton spin orientation through the spin vector $\vec{S}$. According to Eq.~(\ref{eqn:spin vector}) and the TMD parametrizations above, this dependence can be expressed in terms of the polar and azimuthal angles $\theta$ and $\phi$ of the proton polarization.
A particularly simple result is obtained for the longitudinally polarized proton, namely the eigenstates $\ket{m_J=\pm 1/2}$ of the angular momentum operator $\hat{J}_z$, which correspond to $\theta=0$ and $\theta=\pi$, respectively, while the azimuthal angle is immaterial. In this case, the eigenvalues of the $d$ quark spin density matrix reduce to,
\begin{equation}\label{eqn:lambda12}
    \lambda_{1,2}^d\Big(x,k_{\perp};|m_J|=\frac{1}{2}\Big)
    =\frac{1}{2}\bigg(f_1^d(x,\vec k_\perp)\pm\sqrt{\Big(g^d_{1L}(x,\vec k_\perp)\Big)^2+\Big(\frac{k_\perp}{M}h^{d\perp}_{1L}(x,\vec k_\perp)\Big)^2}\bigg).
\end{equation}
The eigenvalue spectrum is therefore unchanged under the reversal of the longitudinal proton polarization, $m_J\rightarrow -m_J$. Consequently, $S_d(m_J=1/2)=S_d(m_J=-1/2)$, consistent with parity invariance.

\subsection{Gluon entanglement}
At leading twist, the gluon-gluon correlators for a spin-$1/2$ hadron can be parameterized in terms of gluon TMDs \cite{Meissner:2007rx},
\begin{equation}
    \delta_\perp^{ij}\Phi^{[ij]}_g(x,\vec k_\perp;S)=f_1^g(x,\vec k_\perp)-\frac{\epsilon^{ij}_\perp k^i_\perp S_\perp^j}{M}f_{1T}^{\perp g}(x,\vec k_\perp),
\end{equation}
\begin{equation}
    i\epsilon_\perp^{ij}\Phi^{[ij]}_g(x,\vec k_\perp;S)=S^3g_{1L}^g(x,\vec k_\perp)+\frac{k^i_\perp S_\perp^i}{M}g_{1T}^g(x,\vec k_\perp),
\end{equation}
\begin{multline}
    -\hat{\boldsymbol{S}}\Phi_g^{[ij]}(x,\vec k_\perp;S)=-\frac{\hat{\boldsymbol{S}}k_\perp^ik_\perp^j}{2M^2}h_{1}^{\perp g}(x,\vec k_\perp)+\frac{S^3\hat{\boldsymbol{S}}k_\perp^i\epsilon_\perp^{jl}k_\perp^l}{2M^2}h_{1L}^{\perp g}(x,\vec k_\perp)\\
    +\frac{\hat{\boldsymbol{S}}k_\perp^i\epsilon_\perp^{jl}S_\perp^l}{2M}\Big(h^g_{1T}(x,\vec k_\perp)+\frac{\vec k_\perp^2}{2M^2}h_{1T}^{\perp g}(x,\vec k_\perp)\Big)\\
    +\frac{\hat{\boldsymbol{S}}k_\perp^i\epsilon_\perp^{jl}(2k_\perp^l\vec k_\perp\cdot\vec S_\perp-S_\perp^l\vec k_\perp^2)}{4M^3}h_{1T}^{\perp g}(x,\vec k_\perp),
\end{multline}
where $\hat{\boldsymbol{S}}$ is the symmetric traceless projection operator defined as,
\begin{equation}
    \hat{\boldsymbol{S}}O^{ij}=\frac{1}{2}(O^{ij}+O^{ji}-\delta_\perp^{ij}O^{kk})
\end{equation}
for a generic tensor $O^{ij}$. The convention $\epsilon_\perp^{12}=1$ is used. Among the eight leading-twist gluon TMDs, $f^{\perp g}_{1T}$, $h_{1L}^{\perp g}$, $h_{1T}^g$ and $h_{1T}^{\perp g}$ 
are $T$-odd and also vanish for the gauge-link-free correlators considered here \cite{Avakian:2010br,Bastami:2020rxn,Maji:2017bcz,Pasquini:2008ax}.

From the block diagonal form of the gluon reduced density matrix (\ref{eqn:gluon reduced density matrix}), the entanglement entropy between the gluon subsystem and the remaining partonic degrees of freedom is given by,
\begin{equation} \label{eqn:gluon entropy}
    S_g(S)=(1-I_{uud})\operatorname{log}\bigg(\frac{P_0^+V}{\pi^3}\bigg) -\sum_{a=1}^{2}\int_0^1dx\int d^2  k_{\perp}
    \lambda_a^g(x,\vec k_{\perp};S)\operatorname{log}\lambda_a^g(x,\vec k_{\perp};S)-I_{uud}\log I_{uud},
\end{equation}
where $\lambda_a^g(x,\vec k_{\perp};S)$ with $a=1,2$ are the two eigenvalues of the gluon polarization density matrix (\ref{eqn:gluon polarization density matrix TMD version}),
\begin{equation}\label{eqn:gluon eigenvalues}
    \lambda_{1,2}^g(x,\vec k_{\perp};S)=\frac{1}{2}\bigg[\Phi^{[11]}_{g}+\Phi^{[22]}_{g}\pm\sqrt{\Big(\Phi^{[22]}_{g}-\Phi^{[11]}_{g}\Big)^2+4\Phi^{[12]}_{g}\Phi^{[21]}_{g}}\bigg].
\end{equation}
Here, $I_{uud}$ is the probability of the zero-gluon sector $|uud\rangle$, while the eigenvalues $\lambda_a^g$ describe the one-gluon block associated with the $|uudg\rangle$ sector. Accordingly, the last term, $-I_{uud}\log I_{uud}$, represents the entropy contribution from the zero-gluon block. The remaining terms arise from the momentum, polarization, and color degrees of freedom of the one-gluon component.

The equations above show that, analogous to the $d$ quark case, the gluon entanglement entropy can also be expressed in terms of the leading-twist gluon TMDs and the spin orientation of the proton. In particular, for a longitudinally polarized proton $\ket{m_J=\pm 1/2}$, the eigenvalues reduce to,
\begin{equation}
    \lambda_{1,2}^g(x,k_{\perp};|m_J|=\frac{1}{2})=\frac{1}{2}\bigg[f_1^g(x,\vec k_\perp)\pm\sqrt{\Big(\frac{k^2}{2M^2}h_1^{\perp g}(x,\vec k_\perp)\Big)^2+\Big(g_{1L}^g(x,\vec k_\perp)\Big)^2}\bigg],
\end{equation}
which is likewise invariant under $m_J\to -m_J$, consistent with parity conservation.

\subsection{Single-$u$ quark entanglement}
\label{sec:single_u_quark}

As discussed in Sec.~\ref{sec:parton density matrix}, the entanglement of the $u$-quark species involves genuine two-particle correlations that cannot, in general, be reconstructed from one-body quark-quark correlators. A complementary characterization of the $u$-quark correlations can nevertheless be obtained from a single-particle reduced density matrix, which admits a direct connection to the corresponding quark TMDs. Related constructions for distinguishing partonic subsystems in the presence of identical fermions have been discussed in studies of valence--sea entanglement~\cite{Ehlers:2022oal, Ehlers:2022oke}.

Although the indistinguishability of the two $u$ quarks precludes a direct decomposition of their Hilbert space into two independent single-quark subsystems, one can investigate the entanglement of an extracted $u$ quark by introducing an appropriate extraction operator. To this end, we define an operator that maps the proton state into the tensor product of an extracted single-quark Hilbert space $\mathcal{H}_{\mathrm{ext}}$ and a residual partonic Hilbert space $\mathcal{H}_{\mathrm{rem}}$,
\begin{equation}
    \mathcal{E}_u
    = \frac{1}{\sqrt{2}}
    \sum_{\alpha}
    \ket{\alpha}_{\mathrm{ext}}\otimes b_{\alpha u},
\end{equation}
where $\alpha$ collectively denotes the momentum, spin, and color quantum numbers in an orthonormal single-particle basis, and $b_{\alpha u}$ is the corresponding annihilation operator. The factor $1/\sqrt{2}$ ensures the normalization of the extracted state $\ket{\Psi_u}=\mathcal{E}_u\ket{\Psi}$, since $\mathcal{E}_u^\dagger\mathcal{E}_u=\hat{N}_u/2$ and exactly two $u$ quarks are present in each retained Fock sector.

Tracing over the residual partonic degrees of freedom yields the single-$u$-quark reduced density matrix,
\begin{equation}
    \rho_u^{(1)}
    = \mathrm{Tr}_{\mathrm{rem}}
    \left(
        \mathcal{E}_u\ket{\Psi}\bra{\Psi}
        \mathcal{E}_u^\dagger
    \right),
\end{equation}
whose matrix elements are
\begin{equation}\label{eqn:single u reduced matrix}
    \bra{\alpha}\rho_u^{(1)}\ket{\beta}
    = \frac{1}{2}
    \bra{\Psi}b_{\beta u}^\dagger b_{\alpha u}\ket{\Psi}.
\end{equation}
In the NWL, momentum conservation and global color symmetry render $\rho_u^{(1)}$ diagonal in momentum and color space. It therefore takes the same form as Eq.~(\ref{eqn:quark reduced density matrix}), with the corresponding spin density matrix given by
\begin{equation}
    \varrho^u
    = \frac{1}{4}
    \begin{pmatrix}
        \Phi_u^{[\gamma^+]}+\Phi_u^{[\gamma^+\gamma^5]}
        &
        \Phi_u^{[i\sigma^{1+}\gamma^5]}
        -i\Phi_u^{[i\sigma^{2+}\gamma^5]}
        \\
        \Phi_u^{[i\sigma^{1+}\gamma^5]}
        +i\Phi_u^{[i\sigma^{2+}\gamma^5]}
        &
        \Phi_u^{[\gamma^+]}-\Phi_u^{[\gamma^+\gamma^5]}
    \end{pmatrix},
\end{equation}
where $\Phi_u^{[\Gamma]}$ denotes the quark-quark correlator for the $u$ quark, defined analogously to Eq.~\eqref{eqn:quark_correlator} with $d$ replaced by $u$ and the same unit-link prescription.
The additional factor of $1/2$ relative to Eq.~(\ref{eqn:quark spin density matrix TMD version}) follows directly from the normalization of the extraction operator.

Accordingly, the von Neumann entropy of the extracted $u$ quark is given by
\begin{equation}\label{eqn:single u quark entropy}
    S_u^{(1)}(S)
    = \log\left(\frac{3P_0^+V}{8\pi^3}\right)
    -\sum_{a=1}^{2}
    \int_0^1 \mathrm{d}x
    \int \mathrm{d}^2 {k}_\perp\,
    \lambda_a^u(x,\vec{k}_\perp;S)
    \log\lambda_a^u(x,\vec{k}_\perp;S),
\end{equation}
where $\lambda_a^u$ are the eigenvalues of $\varrho^u$,
\begin{equation}\label{eqn:single u quark eigenvalues}
    \lambda_{1,2}^u(x,\vec k_{\perp};S)=\frac{1}{4}\bigg[\Phi^{[\gamma^+]}_{u}\pm\sqrt{\Big(\Phi^{[\gamma^+\gamma^5]}_{u}\Big)^2+\Big(\Phi^{[i\sigma^{1+}\gamma^5]}_{u}\Big)^2+\Big(\Phi^{[i\sigma^{2+}\gamma^5]}_{u}\Big)^2}\bigg].
\end{equation}
Together with the TMD parametrizations in Eqs.~(\ref{eqn:quark TMD1}-\ref{eqn:quark TMD3}), the above expressions also establish a direct connection between the single-$u$-quark entanglement entropy and the leading-twist $T$-even $u$-quark TMDs of the proton. This entropy characterizes the correlations between the extracted $u$ quark and the residual partonic system, including those associated with fermionic exchange antisymmetry, and is distinct from the entanglement entropy of the entire $u$-quark species.

\section{Numerical results}\label{sec:numerical_results}
\subsection{Proton TMDs from BLFQ}

For the numerical evaluation of the entanglement entropies, we employ the leading-twist T-even proton TMDs obtained within the BLFQ framework \cite{Vary:2009gt}, with quark TMDs evaluated in both the three- and four-body Fock sector truncations and gluon TMDs in the four-body truncation \cite{Hu:2022ctr,Zhu:2024awq,Yu:2024mxo}. These TMDs are calculated from the corresponding proton LFWFs.
In these BLFQ calculations, the gauge links in the TMD correlators are approximated by unity, consistent with the correlators entering the reduced density matrices constructed in Sec.~\ref{sec:formalism}.
 The proton LFWFs are obtained by solving the light-front Schr\"{o}dinger equation \cite{Lepage:1980fj,Pauli:1985pv},
\begin{equation}
    \mathcal H_\text{eff}\ket{\psi(P,S)}=M^2\ket{\psi(P,S)},
\end{equation}
where $\mathcal H_\text{eff}=P^+\hat{P}^-$ is the light-front mass-squared Hamiltonian in the briet frame $\vec P_\perp=0$, and $M$ is the corresponding mass. The effective Hamiltonians employed in the three- and four-body calculations differ in their explicit partonic content. For the valence-only calculation, the effective Hamiltonian contains the quark kinetic energy, a three-dimensional confining interaction, and
an effective one-gluon-exchange interaction \cite{Mondal:2019jdg}. In the four-body calculation, the light-front QCD Hamiltonian is restricted to the three- and four-body sectors, thereby incorporating the dynamical quark-gluon interaction, together with a confining interaction in the valence sector \cite{Mondal:2021wfq,Xu:2022yxb}.

In the BLFQ approach, the Hamiltonian is represented as a matrix $[\mathcal H]_{ij}=\braket{i|\mathcal H|j}$ in a prescribed basis $\ket{i}$. The longitudinal basis consists of plane waves defined in a one-dimensional box of length $2L$, with periodic and antiperiodic boundary conditions for bosons and fermions, respectively. The longitudinal momentum is therefore discretized as $p_i^+=(2\pi k_i)/L$, where $k_i$ takes integer values for bosons and half-integer values for fermions.
In the transverse plane, the single-particle basis is formed by two-dimensional harmonic oscillator functions $\phi_{n_im_i}(\vec q_{i\perp},b)$ with $n_i$ and $m_i$ being the radial and orbital angular momentum quantum numbers and $b$ being the scale parameter.
In the practical calculations, we introduce two truncation parameters to limit the infinite bases in the longitudinal and transverse directions. The longitudinal truncation parameter $K$ is defined by,
\begin{equation}\label{eqn:K}
    K=\frac{P^+L}{2\pi}.
\end{equation}
The transverse truncation $N_\text{max}$ restricts the two-dimensional harmonic oscillator functions according to,
\begin{equation}\label{eqn:Nmax}
    \sum_i (2n_i+|m_i|+1)\leq N_\text{max}.
\end{equation}
The truncation $N_{\max}$ simultaneously introduces characteristic infrared and ultraviolet momentum scales with $\Lambda_\text{IR}\sim b/\sqrt{N_\text{max}}$ and $\Lambda_\text{UV}\sim b\sqrt{N_\text{max}}$ \cite{Wiecki:2014ola,Zhao:2014xaa}. Thus, the truncation parameters $K$ and $N_{\max}$ control the longitudinal and transverse momentum resolutions in BLFQ, respectively.

To evaluate the continuous-variable entanglement entropy, the box-regularization parameters appearing in $P_0^+V=P_0^+LL_\perp^2$ must be related consistently to the finite BLFQ basis. In our previous work, this relation was established by matching the entropy evaluated in the truncated two-dimensional harmonic oscillator basis to that in the transverse-momentum representation, yielding \cite{Zhang:2026pff},
\begin{equation}
    L_\perp=\frac{2\pi\sqrt{3N_\text{max}}}{b},
\end{equation}
which gives,
\begin{equation}\label{eqn:IR parameter}
    P_0^+V=(2\pi)^3\times\frac{3KN_\text{max}}{b^2}.
\end{equation}
These relations provide the IR regularization entering the
entanglement entropy directly in terms of the BLFQ basis parameters.

\begin{figure}
\centering 
\subfigure[\ ]{\includegraphics[width=.32\textwidth]{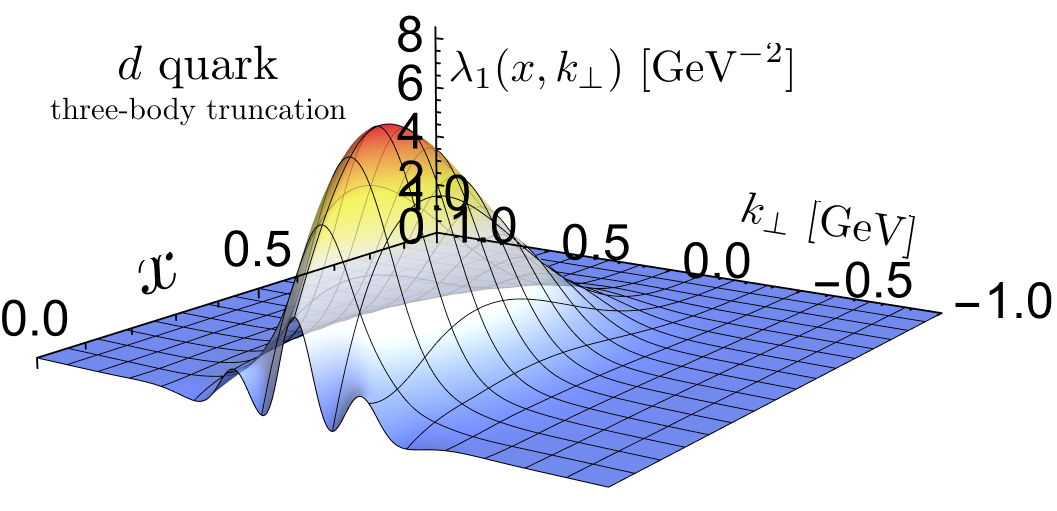}} \hspace{0.04\textwidth}
\subfigure[\ ]{\includegraphics[width=.32\textwidth]{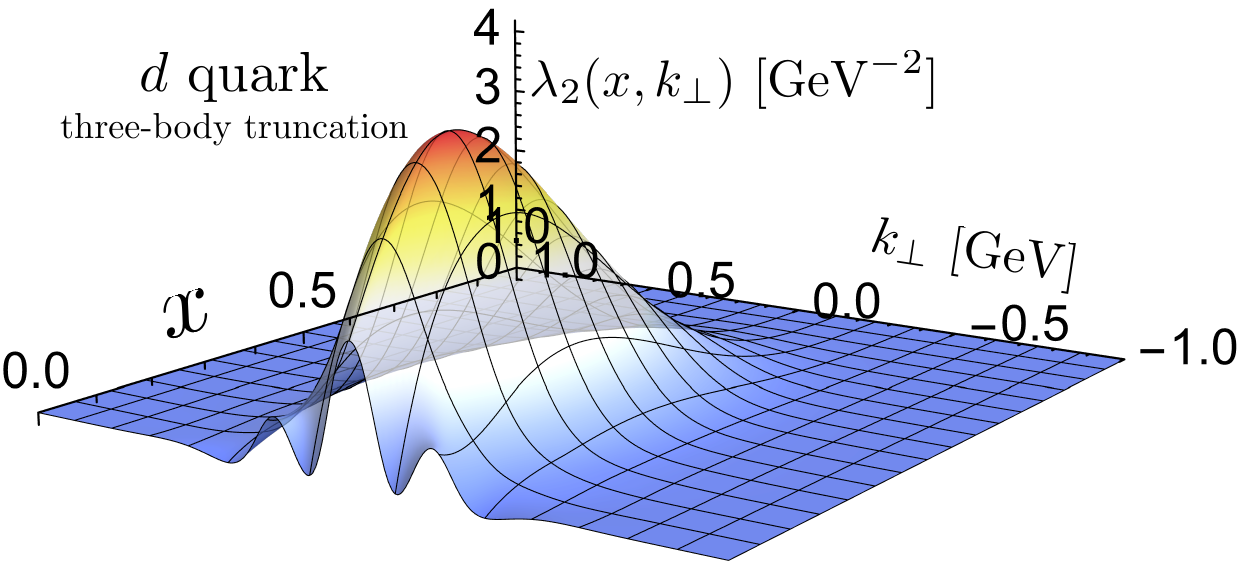}} \par\vspace{0.5em}
\subfigure[\ ]{\includegraphics[width=.32\textwidth]{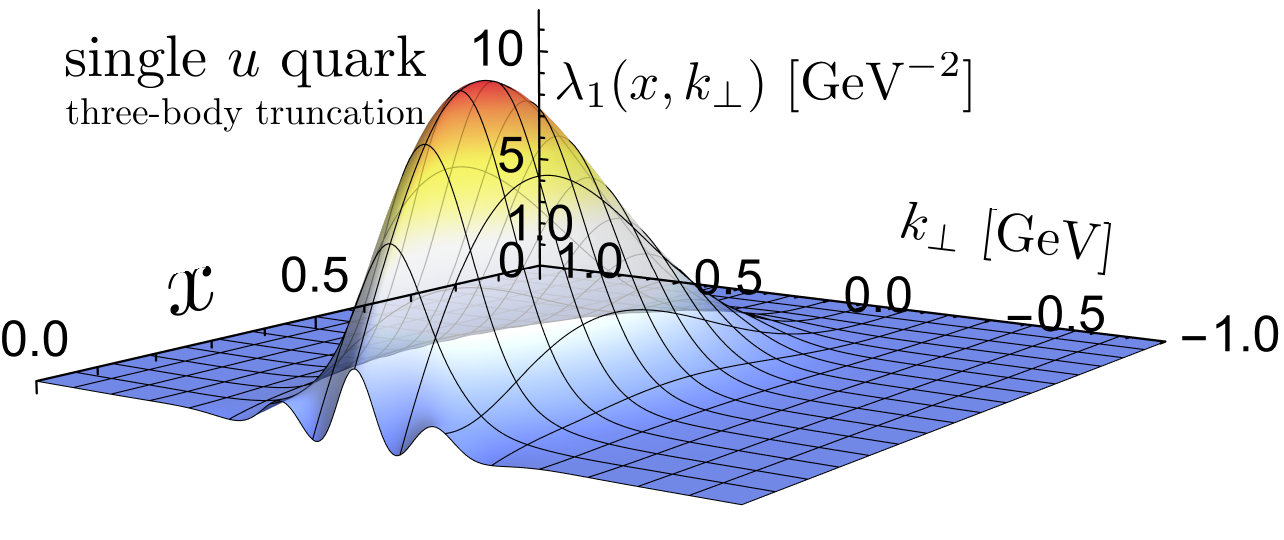}} \hspace{0.04\textwidth}
\subfigure[\ ]{\includegraphics[width=.32\textwidth]{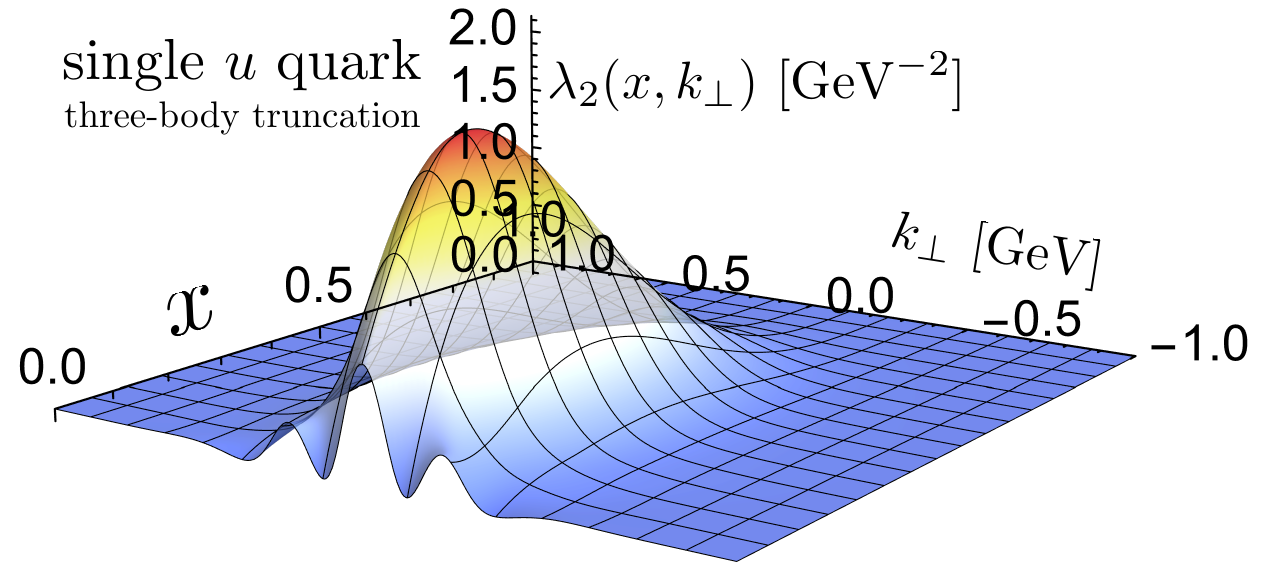}} \par\vspace{0.5em}
\caption{Momentum-space distributions of the eigenvalues
$\lambda_{1,2}(x,k_\perp)$ of the $d$ quark and single $u$ quark
spin density matrices for a longitudinally polarized proton within the three-body truncation.}
\label{fig:Lambda_three-body}
\end{figure}

\begin{figure}
\centering 
\subfigure[\ ]{\includegraphics[width=.32\textwidth]{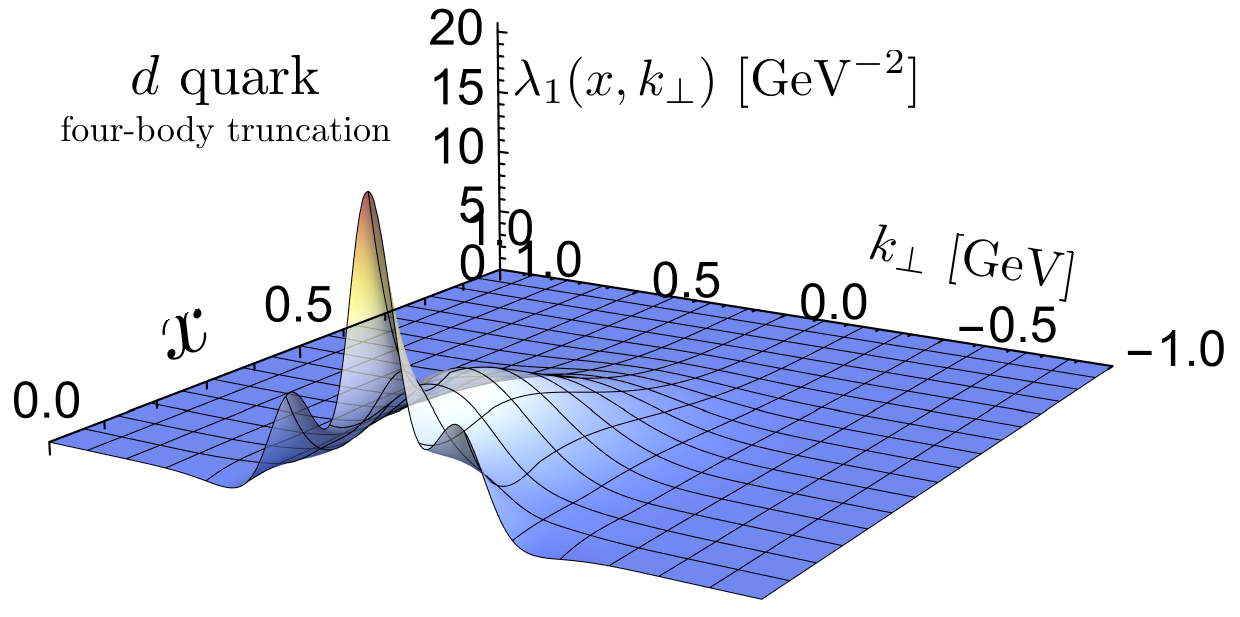}} \qquad
\subfigure[\ ]{\includegraphics[width=.32\textwidth]{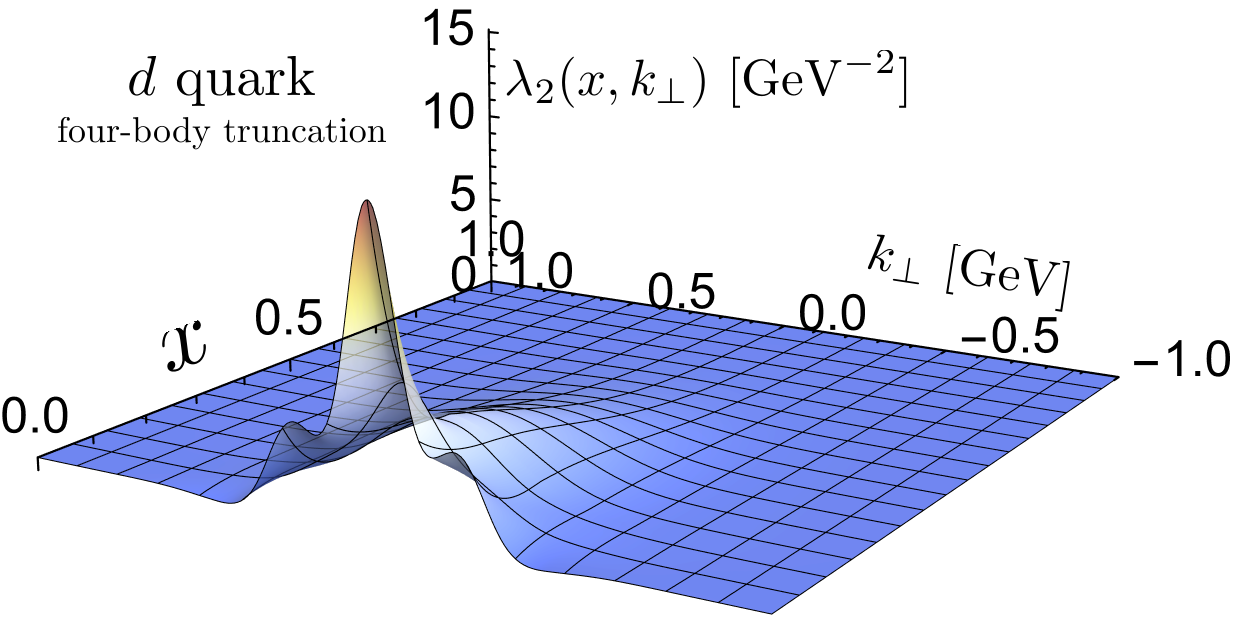}}  \\
\subfigure[\ ]{\includegraphics[width=.32\textwidth]{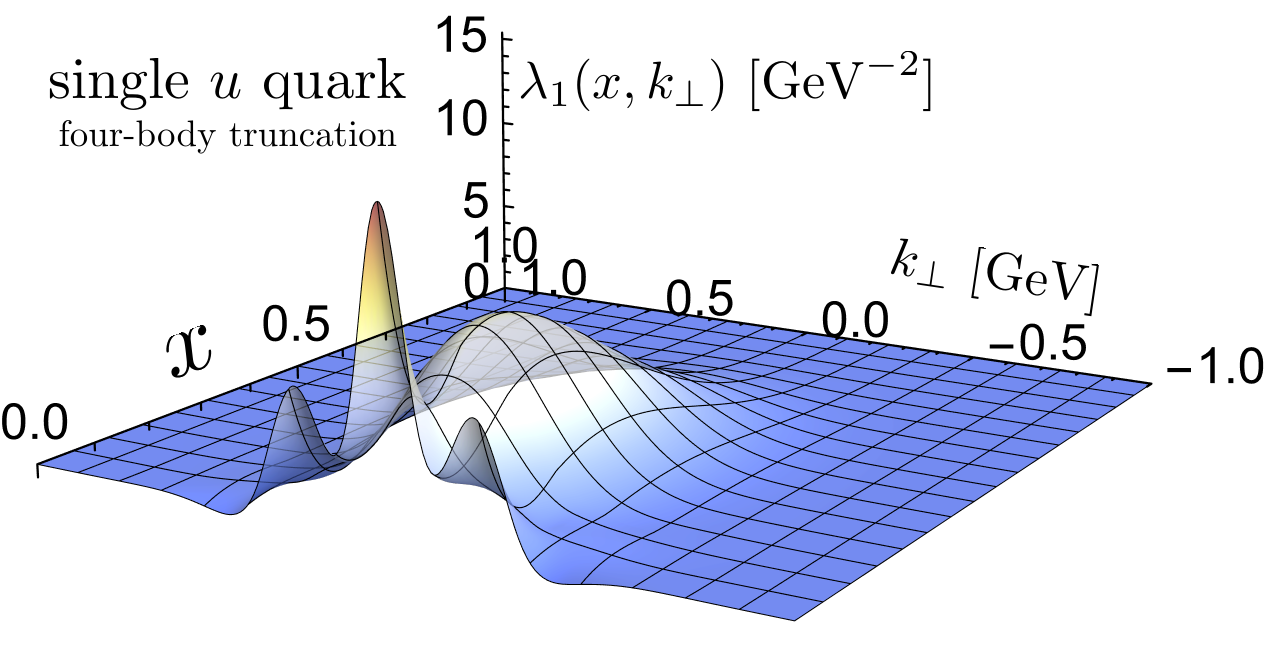}} \qquad
\subfigure[\ ]{\includegraphics[width=.32\textwidth]{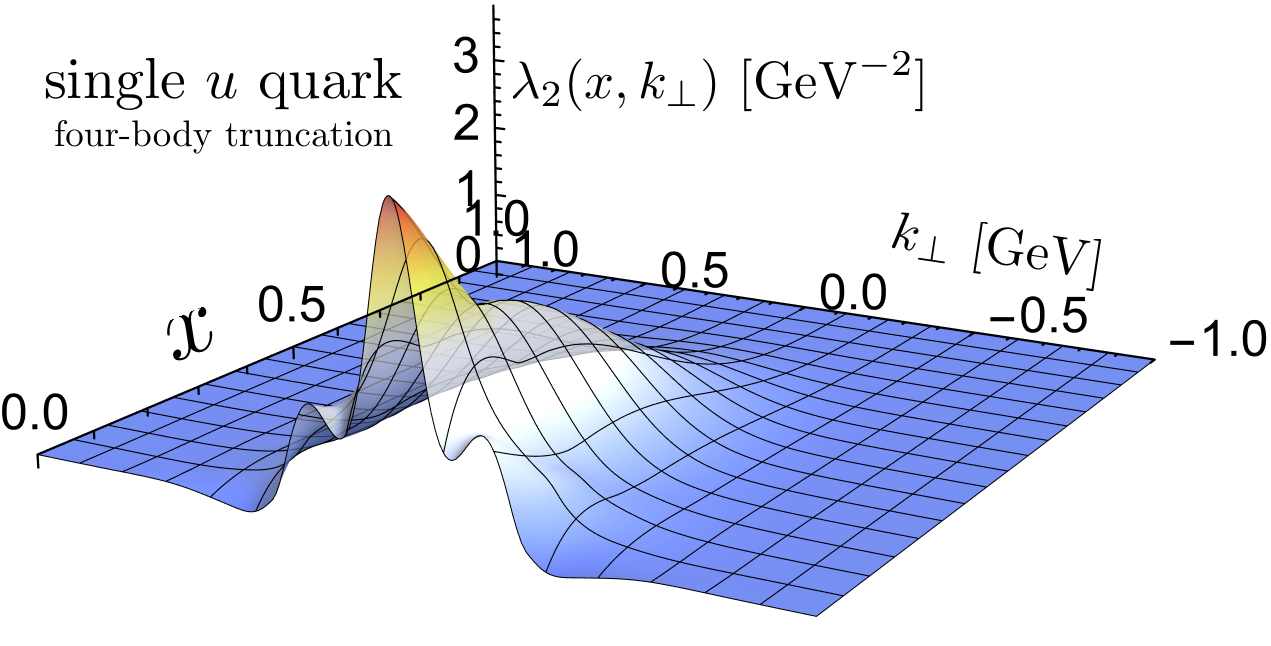}} \\
\subfigure[\ ]{\includegraphics[width=.32\textwidth]{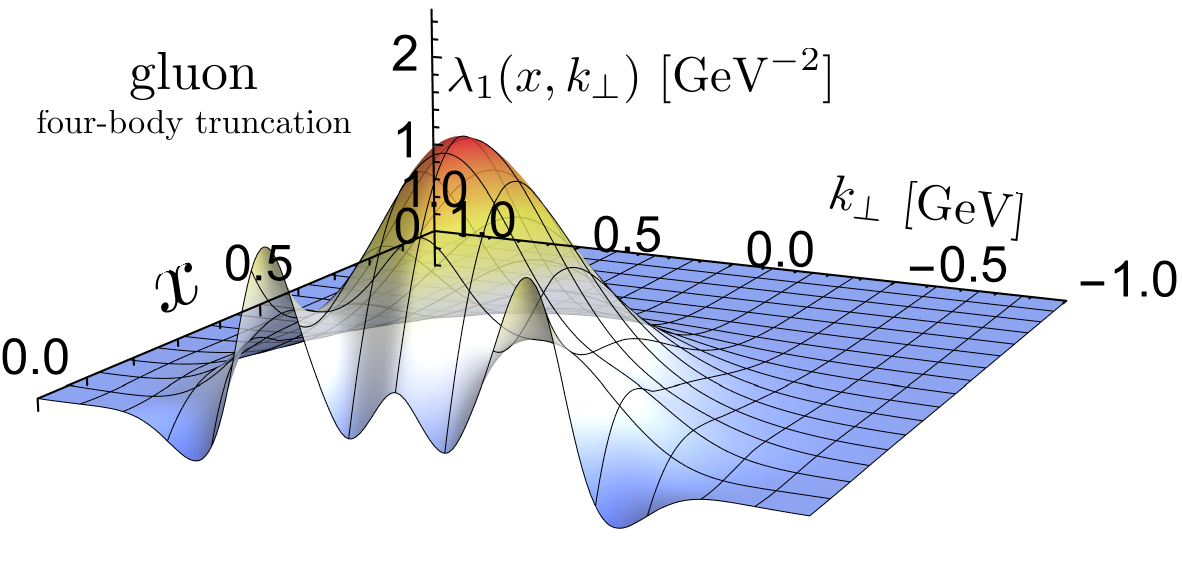}} \qquad
\subfigure[\ ]{\includegraphics[width=.32\textwidth]{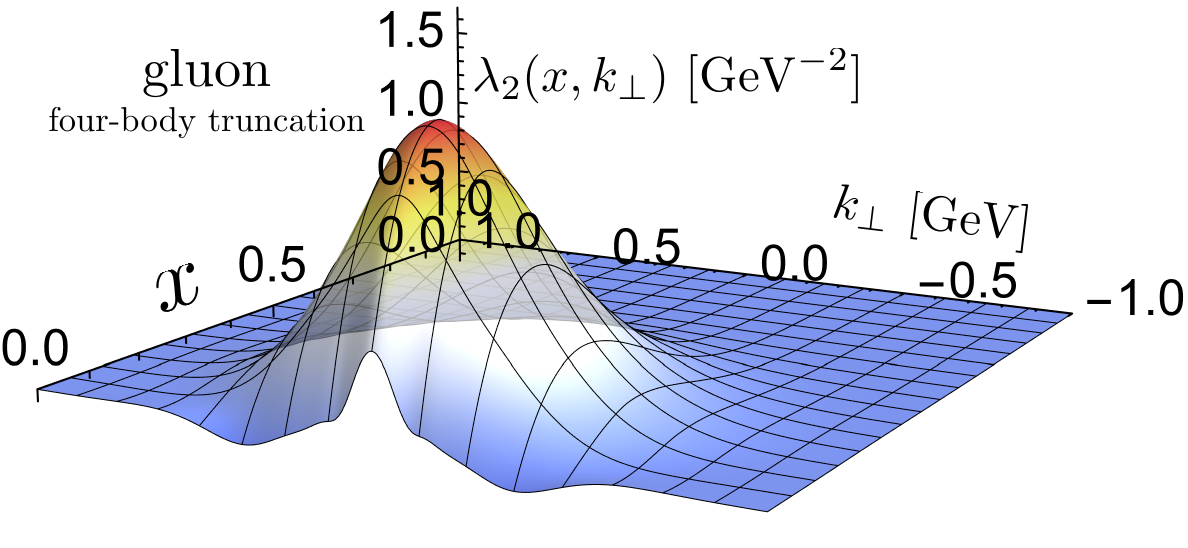}}
\caption{Momentum-space distributions of the eigenvalues
$\lambda_{1,2}(x,k_\perp)$ of the $d$ quark and single $u$ quark
spin density matrices and the gluon polarization density matrix
for a longitudinally polarized proton within the four-body truncation.}
\label{fig:Lambda_four-body}
\end{figure}

Figures~\ref{fig:Lambda_three-body} and \ref{fig:Lambda_four-body} present the momentum-space distributions of the eigenvalues $\lambda_{1,2}(x,k_\perp)$ of the $d$-quark and single-$u$-quark spin density matrices and the gluon polarization density matrix, given by Eqs.(\ref{eqn:d quark eigenvalues}),(\ref{eqn:single u quark eigenvalues}) and (\ref{eqn:gluon eigenvalues}), respectively, for a longitudinally polarized proton within the three- and four-body Fock sector truncations. These eigenvalue distributions exhibit distinct features among the different partonic subsystems and form the basis for evaluating the corresponding entanglement entropies and their momentum-space densities discussed below.

\subsection{Entanglement entropy}

\begin{figure}
\centering 
\subfigure[\ ]{\includegraphics[width=.46\textwidth]{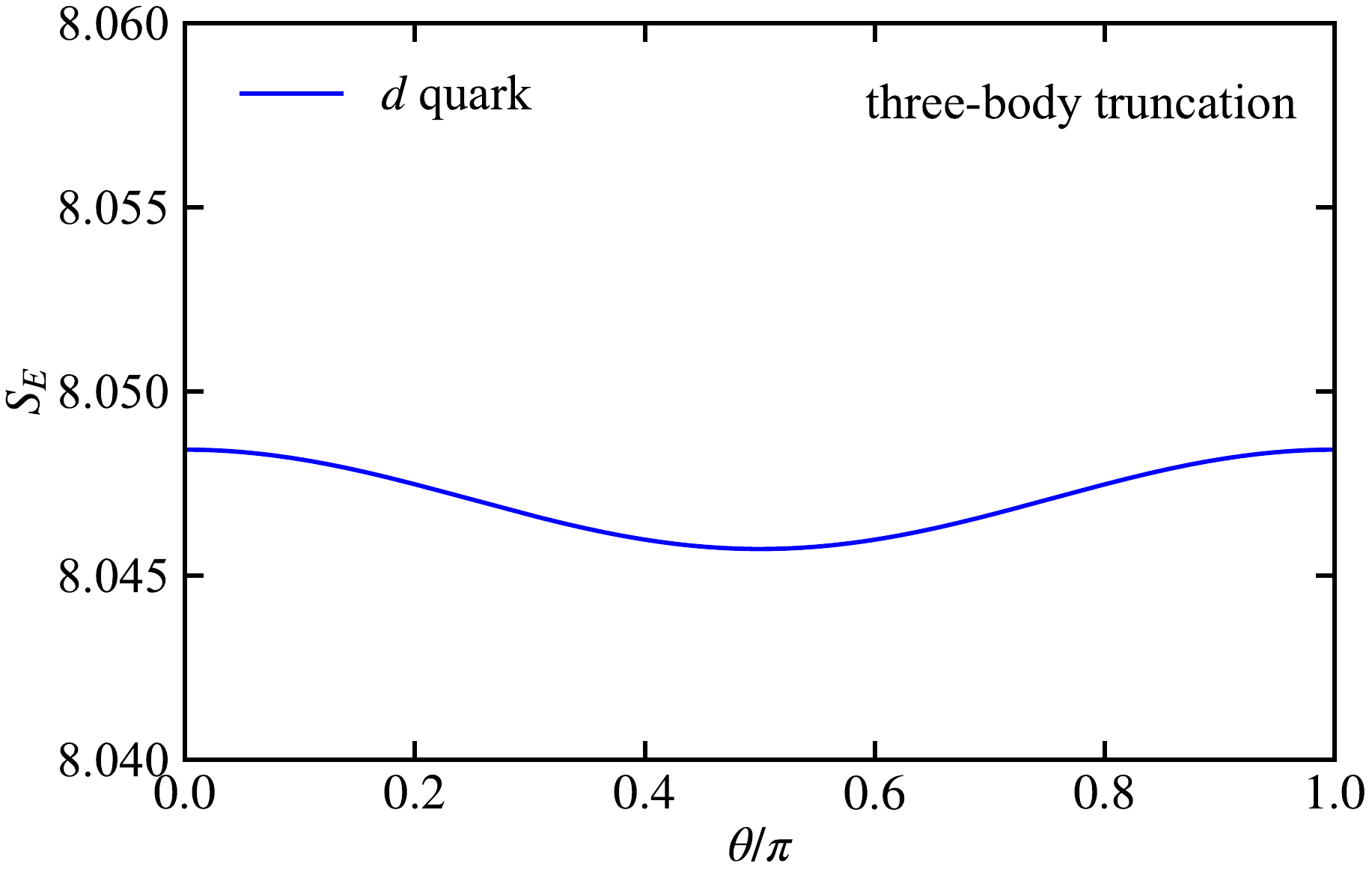}} \hfill
\subfigure[\ ]{\includegraphics[width=.46\textwidth]{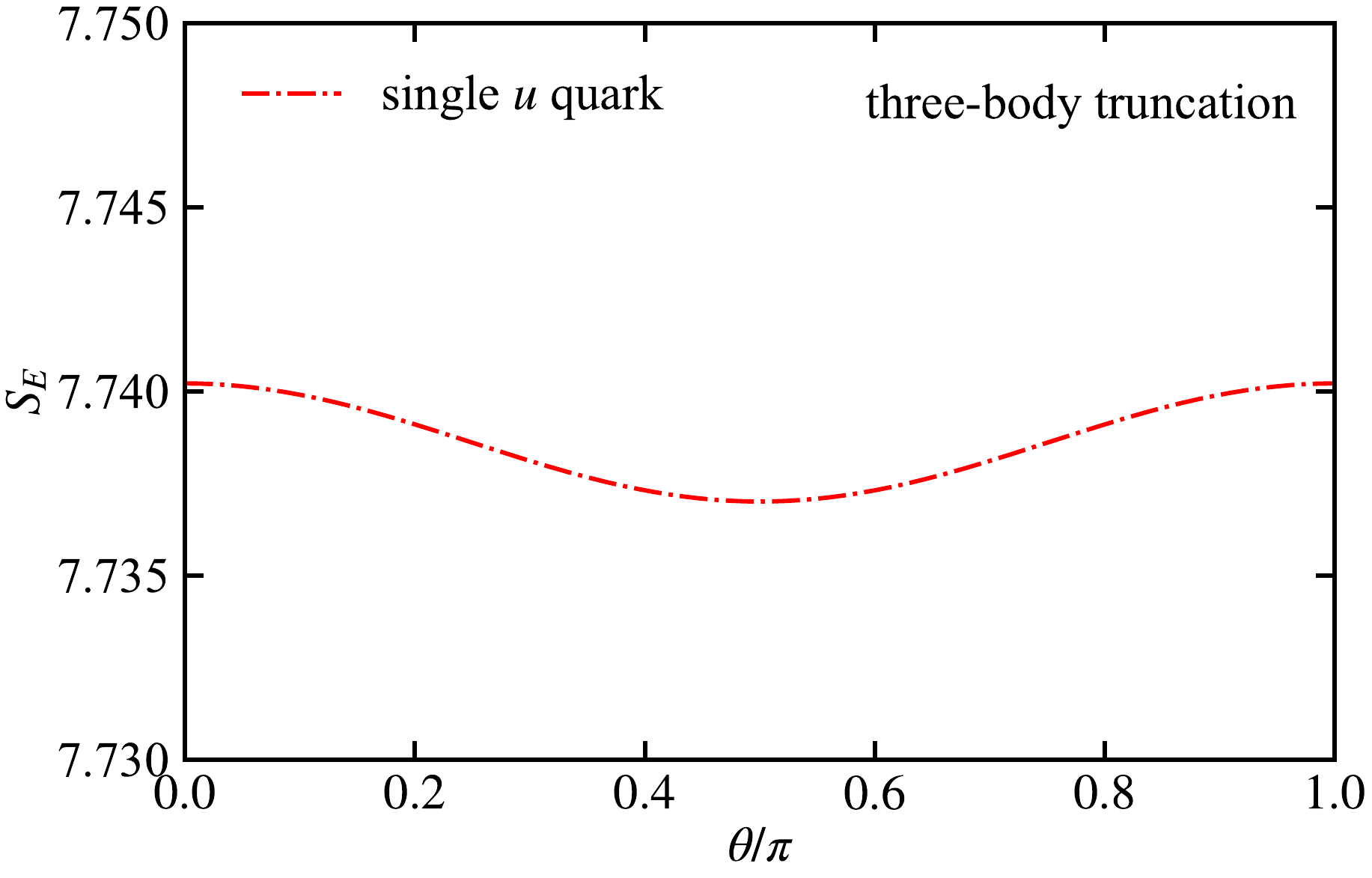}} \hfill
\subfigure[\ ]{\includegraphics[width=.46\textwidth]{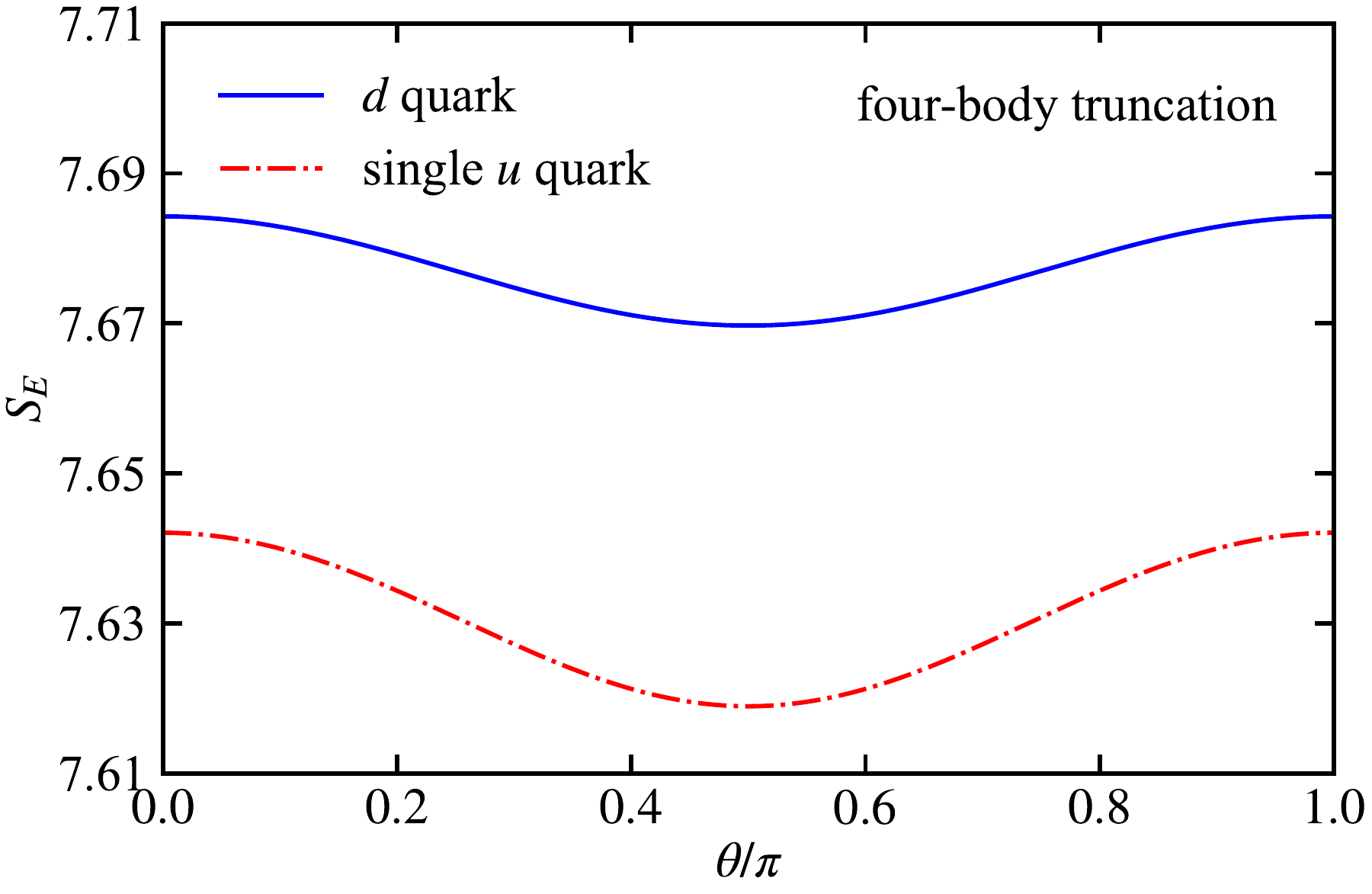}} \hfill
\subfigure[\ ]{\includegraphics[width=.46\textwidth]{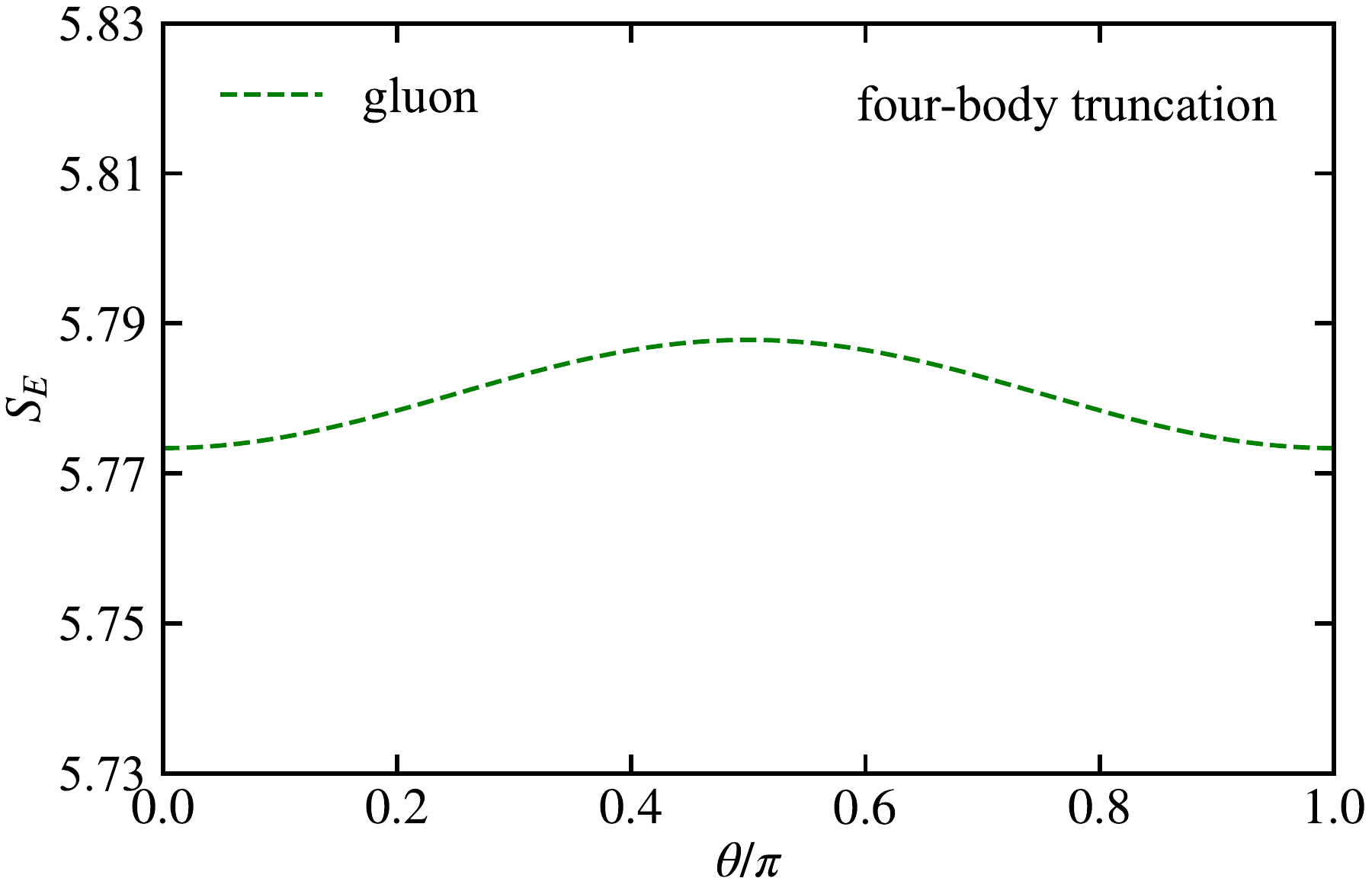}}
\caption{Partonic entanglement entropies as functions of the proton spin polar angle $\theta$.}
\label{fig:entropy}
\end{figure}

Using the BLFQ TMDs introduced in the previous subsection, we evaluate the entanglement entropies of the $d$ quark, the gluon, and the extracted $u$ quark subsystem according to Eqs.~(\ref{eqn:d quark entropy}), (\ref{eqn:gluon entropy}), and (\ref{eqn:single u quark entropy}), respectively, within the corresponding Fock-space truncations. The infrared parameters entering the entanglement entropy are fixed according to Eq.~(\ref{eqn:IR parameter}). In the three-body truncation, the BLFQ truncation parameters are $K=16.5$ and $N_{\max}=10$, and the scale parameter is $b=0.6~\mathrm{GeV}$ \cite{Hu:2022ctr}, yielding $P_0^+V/(8\pi^3)=1375~\mathrm{GeV}^{-2}$. For the four-body truncation, $K=16.5$, $N_{\max}=9$, and $b=0.7~\mathrm{GeV}$ \cite{Zhu:2024awq,Yu:2024mxo}, yielding $P_0^+V/(8\pi^3)=909~\mathrm{GeV}^{-2}$. Since different interactions, basis truncations and scale parameters are employed in the two truncations, their absolute entropy values should not be compared directly.

Figure~\ref{fig:entropy} shows the partonic entanglement entropies as functions of the proton spin polar angle $\theta$. Owing to rotational symmetry around the longitudinal direction, the entropy is independent of the spin azimuthal angle $\phi$ and depends only on $\theta$.
A clear hierarchy is observed among the partonic entanglement entropies. In both truncations, the $d$-quark entropy is larger than that of the extracted $u$ quark, revealing differences between the two quark flavors. In the four-body truncation, the quark entropies are also substantially larger than the gluon entropy. This difference can be qualitatively related to the Fock sector structure, since the gluon appears only in the $\ket{uudg}$ sector, whereas the quarks are present in both retained sectors.
The quark entropies exhibit a smooth angular dependence, with maxima for longitudinal polarization and minima for transverse polarization, while the gluon shows the opposite trend. All entropies are symmetric about $\theta=\pi/2$, reflecting the symmetry under reflection of the spin direction across the transverse plane. Their overall dependence on proton polarization is moderate within the present BLFQ calculations, in marked contrast to our previous results for spin-1 heavy quarkonium~\cite{Zhang:2026pff}, where a much stronger polarization dependence was found.

\begin{figure}
\centering 
\subfigure[\ ]{\includegraphics[width=.46\textwidth]{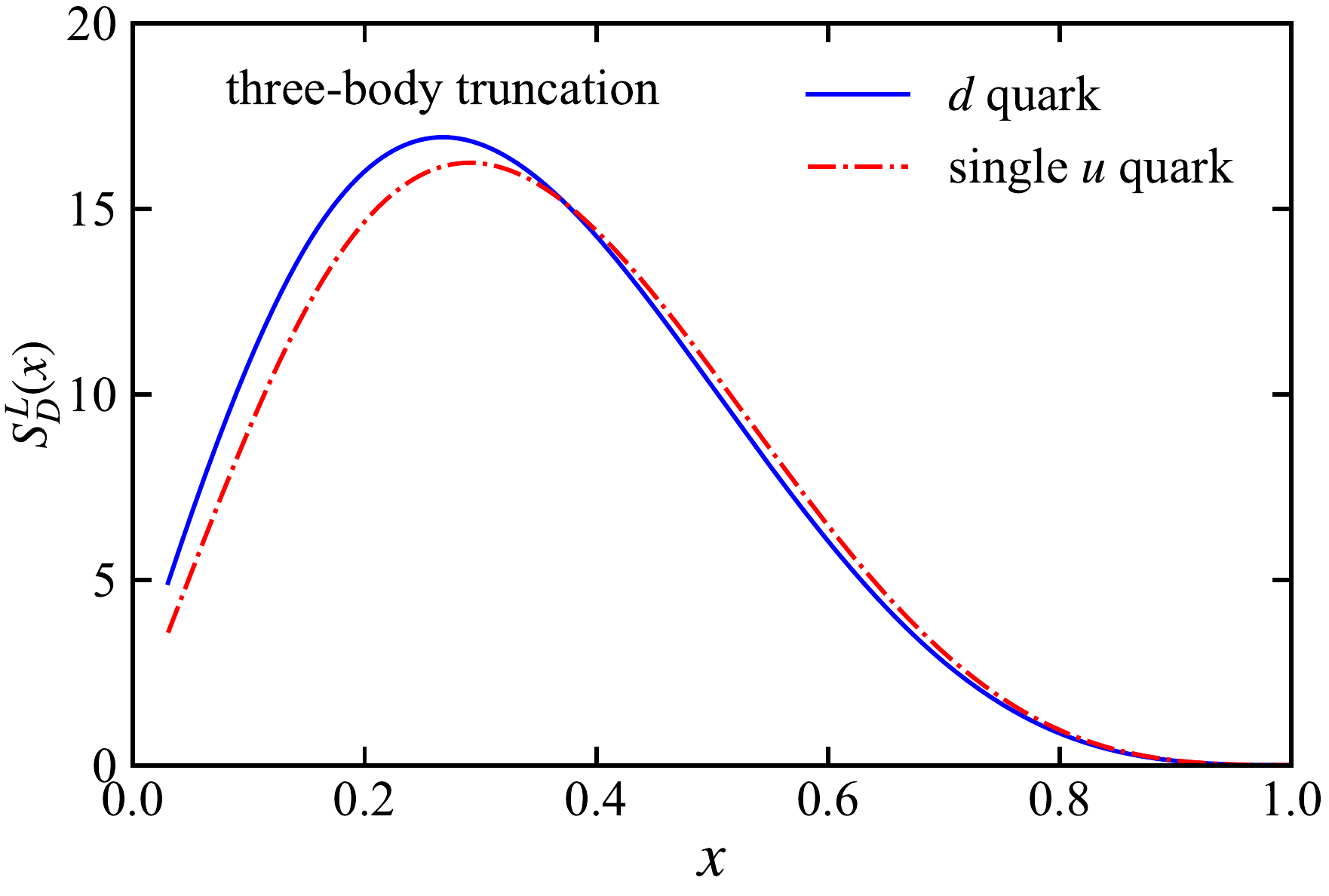}} \hfill
\subfigure[\ ]{\includegraphics[width=.46\textwidth]{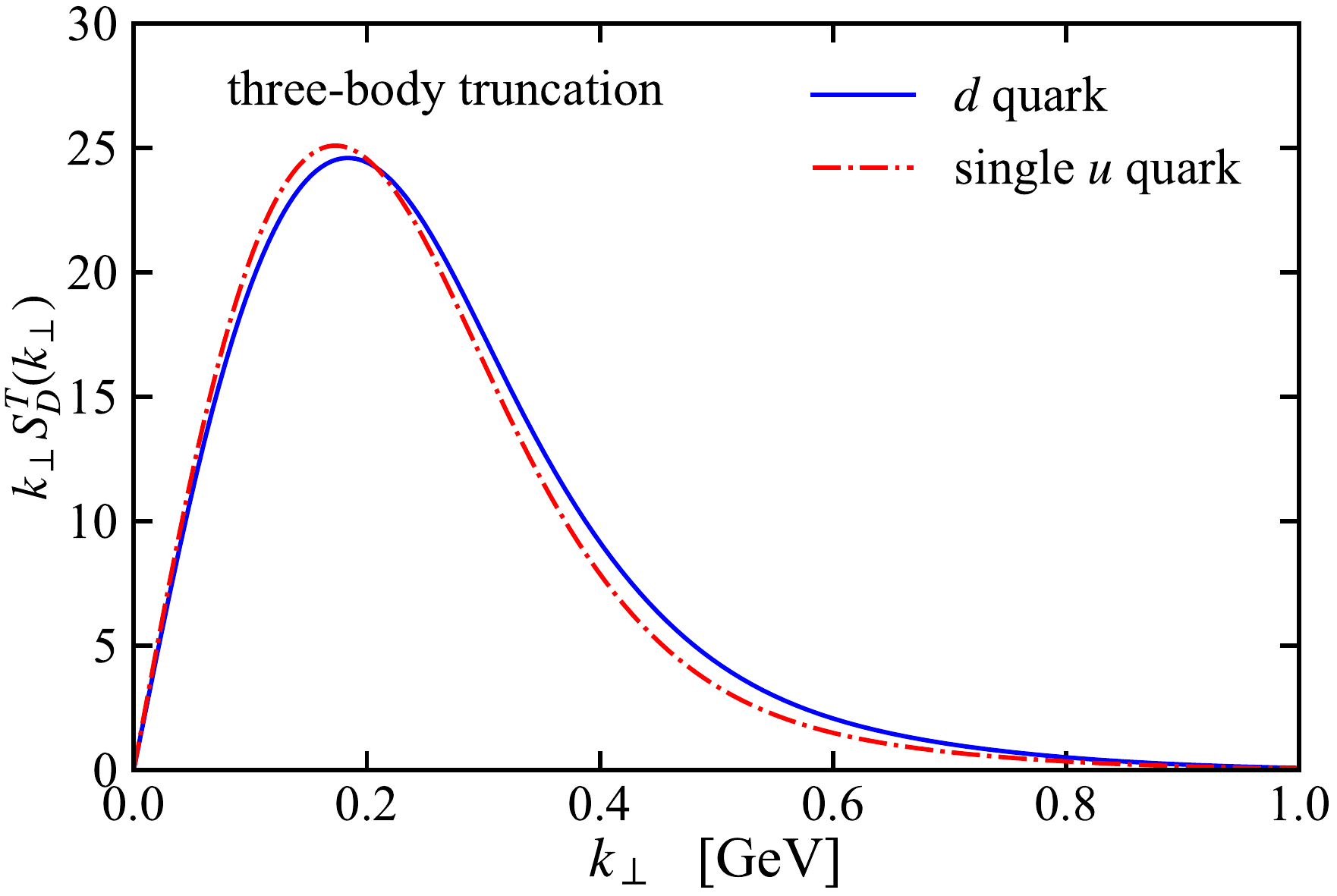}}
\hfill
\subfigure[\ ]{\includegraphics[width=.46\textwidth]{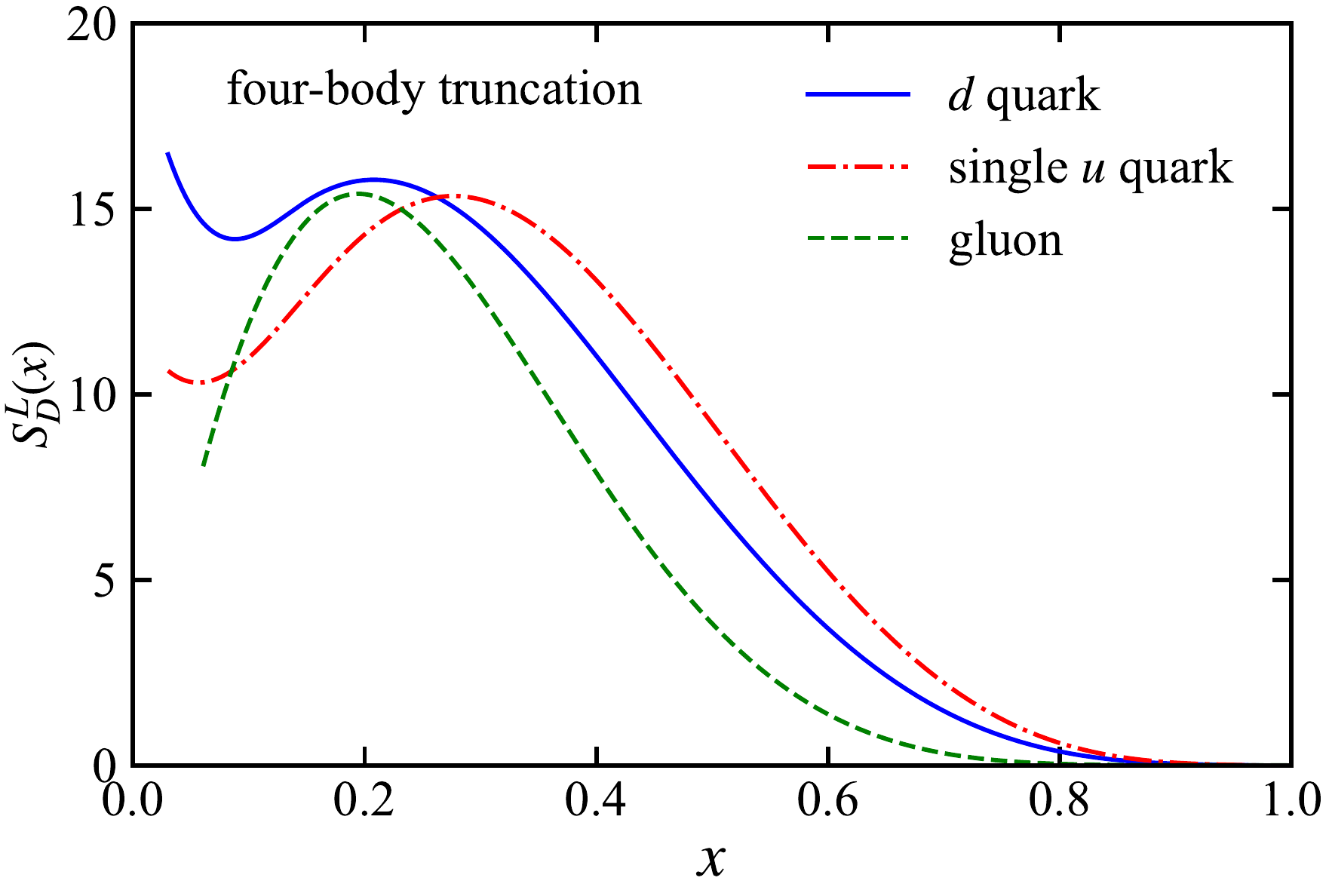}} \hfill
\subfigure[\ ]{\includegraphics[width=.46\textwidth]{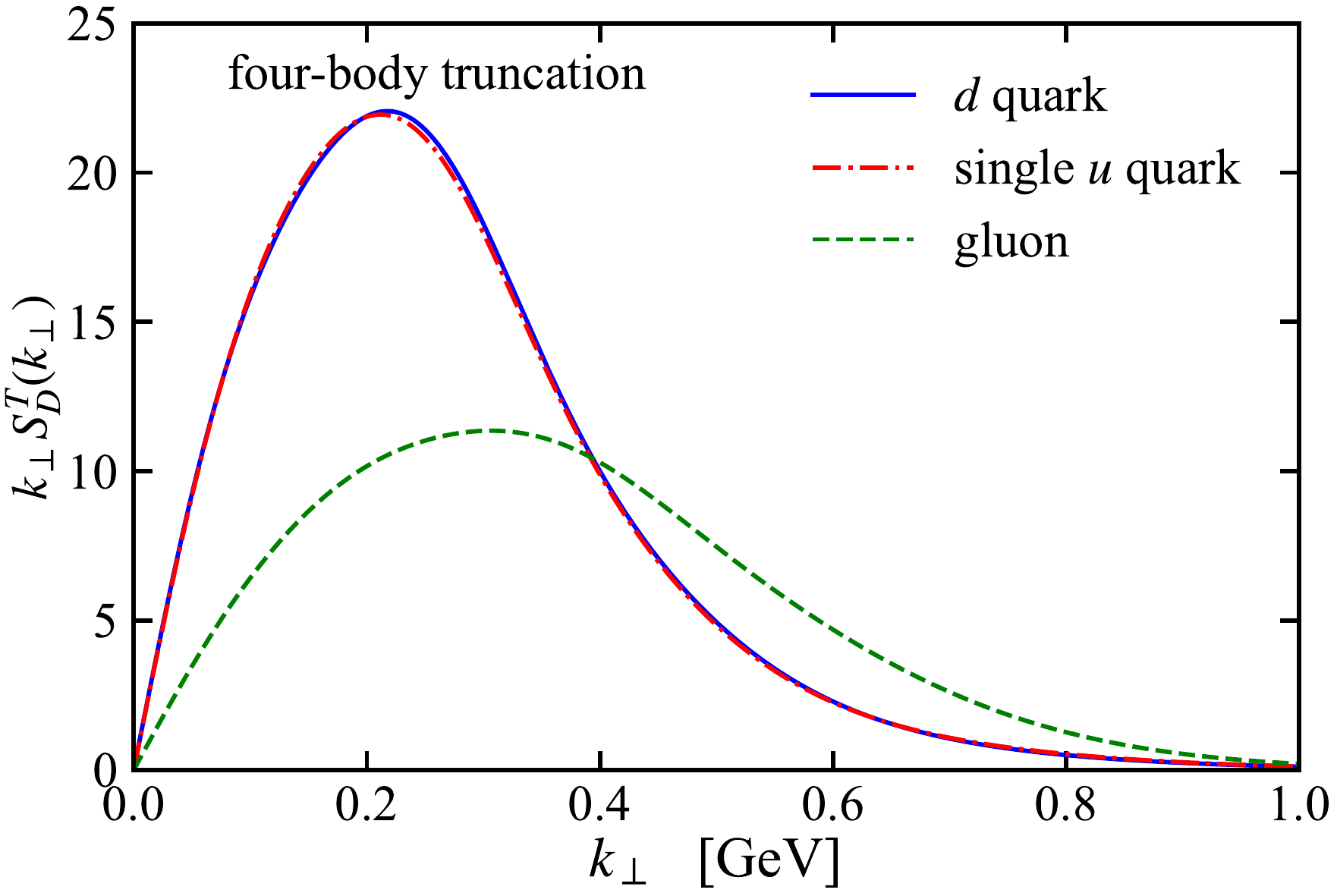}}
\caption{Longitudinal and transverse momentum distributions of the partonic entanglement entropies for a longitudinally polarized  proton.}
\label{fig:longitudinal entropy density}
\end{figure}

\begin{figure}
\centering 
\subfigure[\ ]{\includegraphics[width=.46\textwidth]{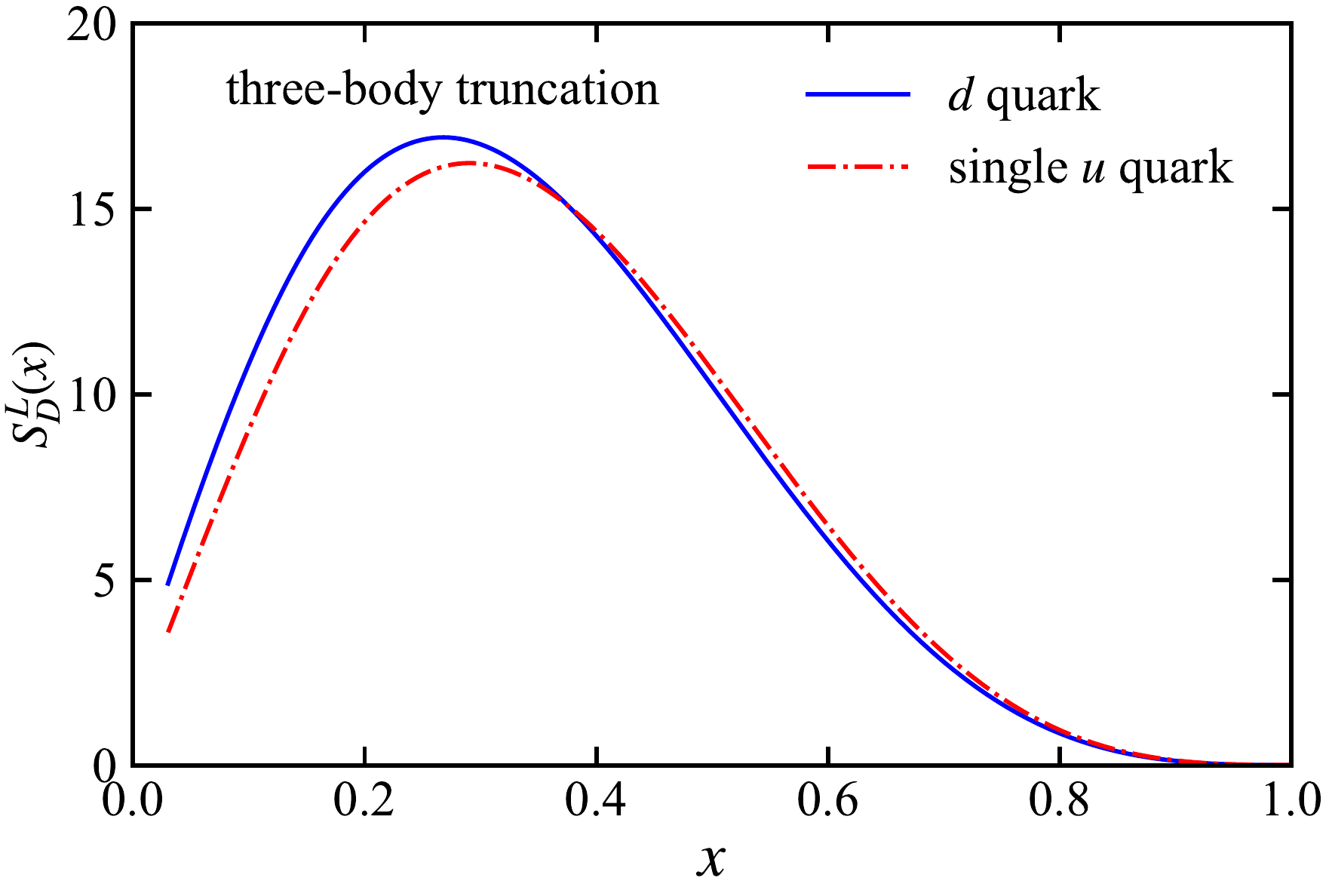}} \hfill
\subfigure[\ ]{\includegraphics[width=.46\textwidth]{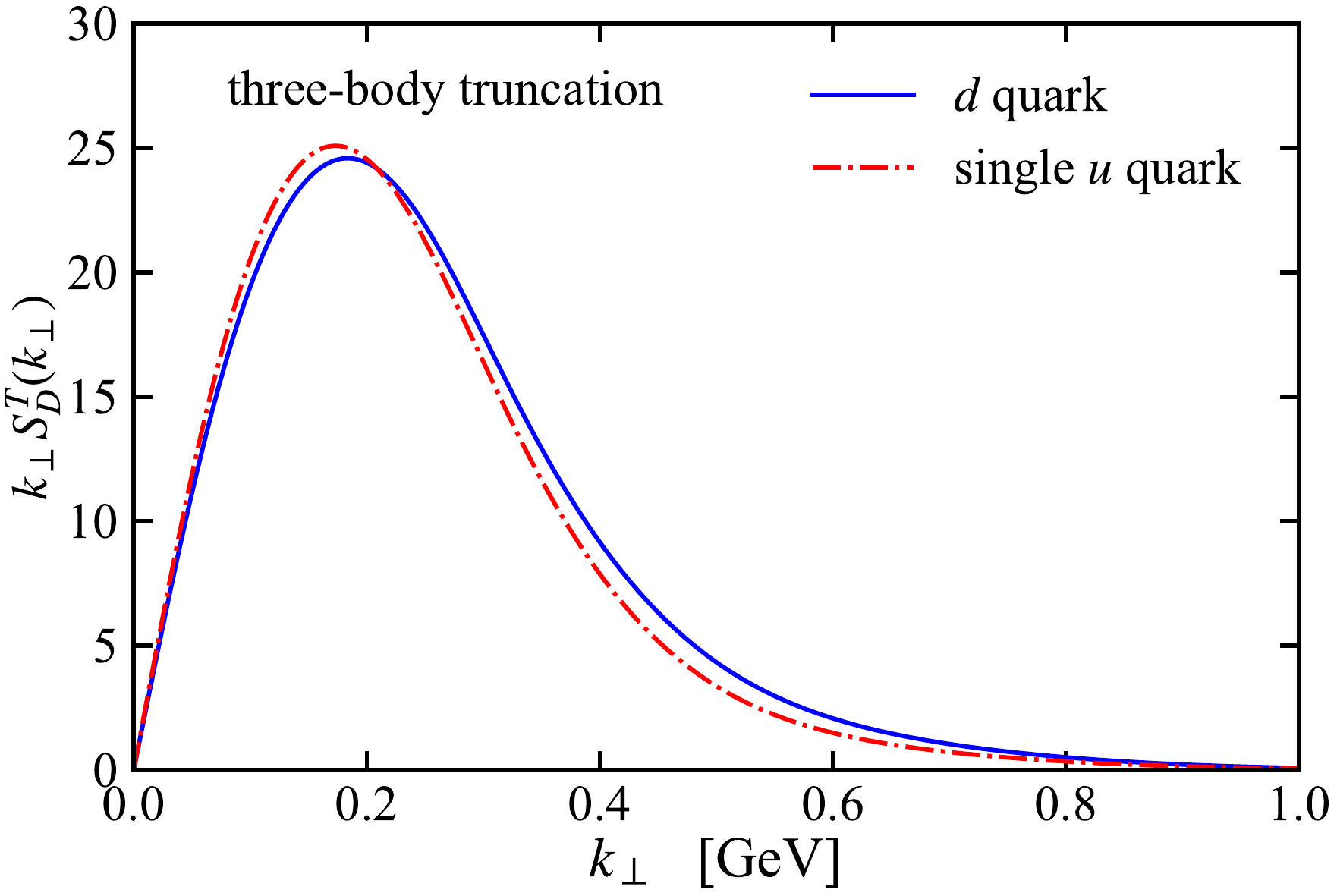}}
\hfill
\subfigure[\ ]{\includegraphics[width=.46\textwidth]{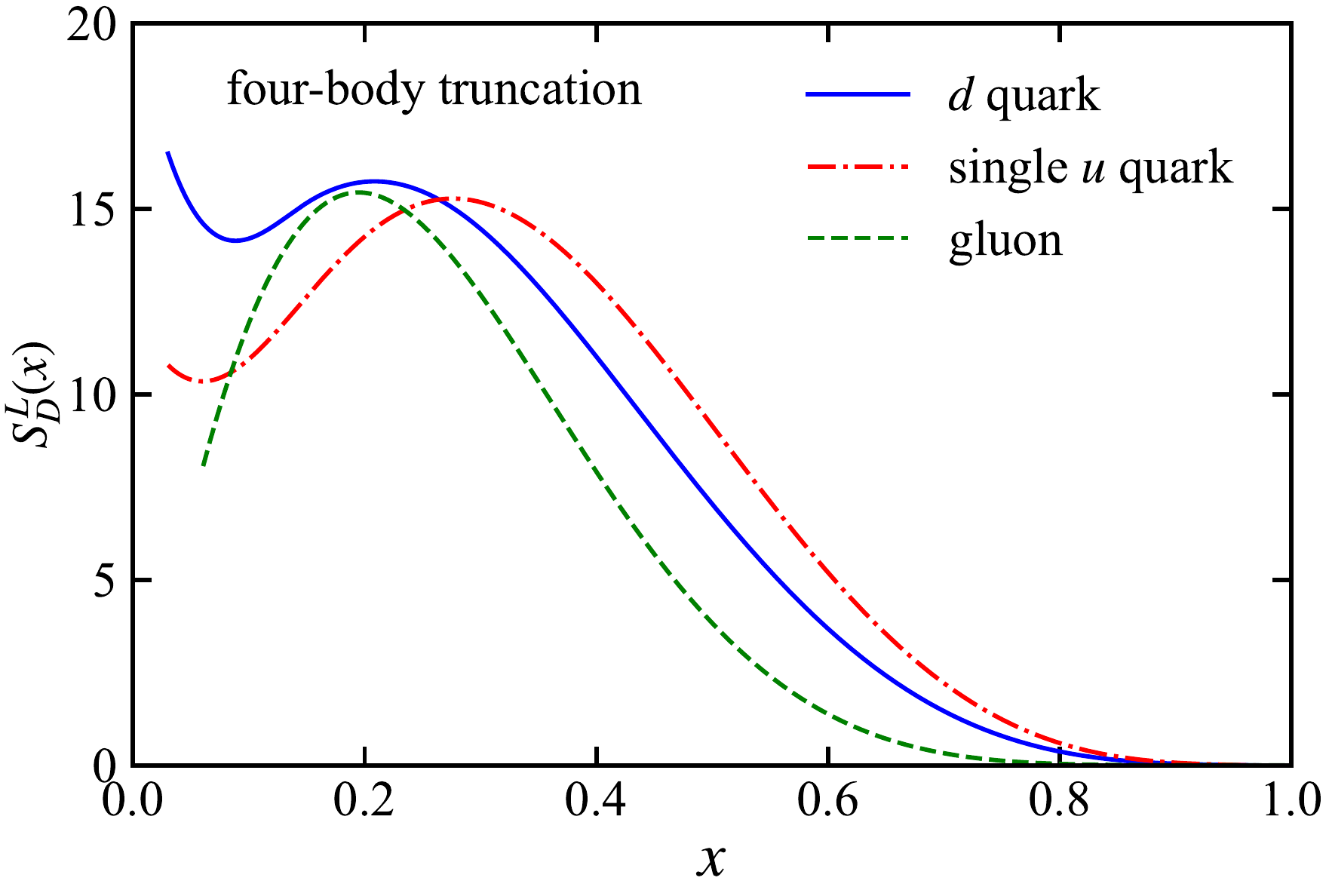}} \hfill
\subfigure[\ ]{\includegraphics[width=.46\textwidth]{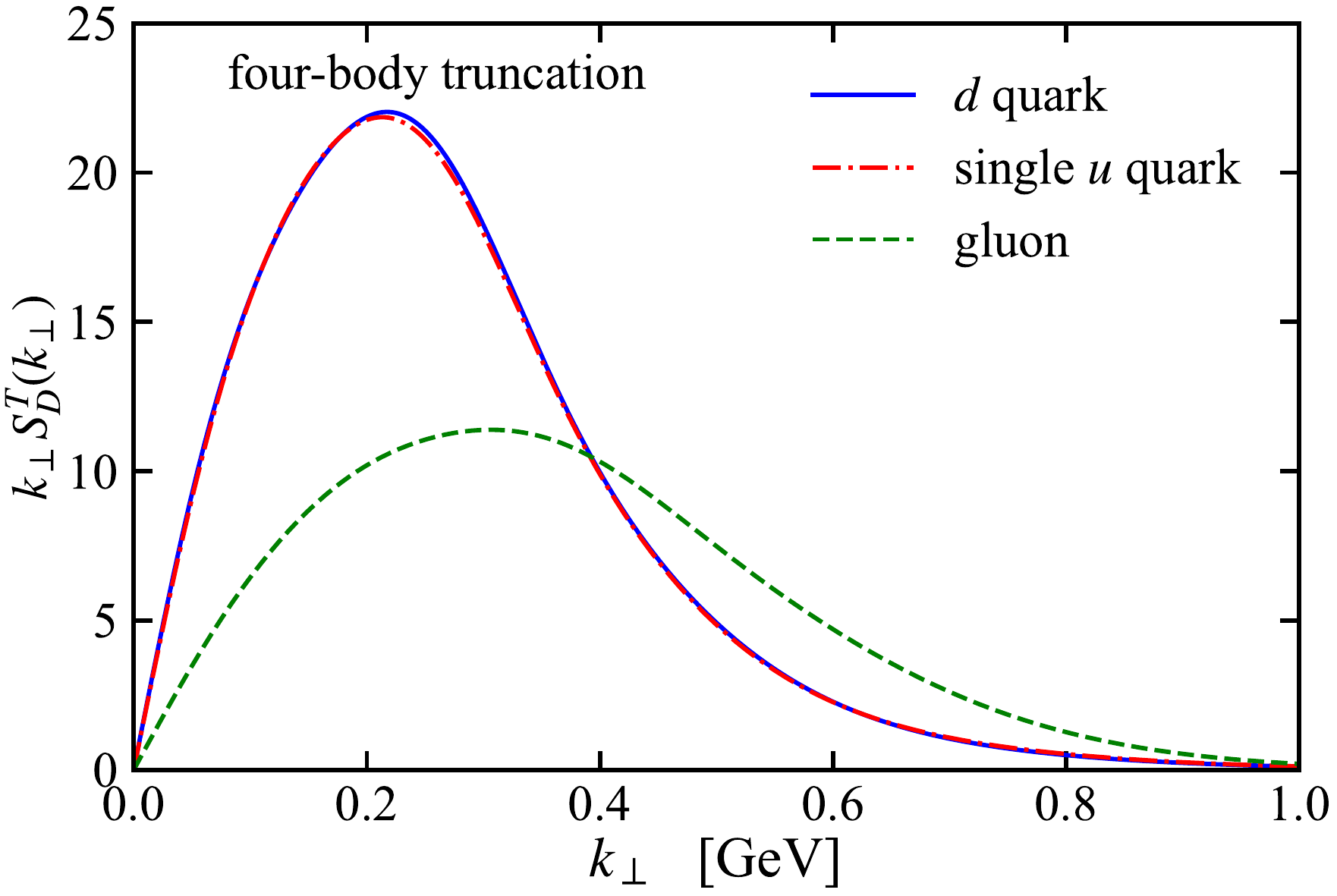}}
\caption{Longitudinal and transverse momentum distributions of the partonic entanglement entropies for a transversely polarized proton.}
\label{fig:transverse entropy density}
\end{figure}

To further characterize the momentum-space distribution of the entanglement, we introduce the longitudinal entropy density
\begin{equation}
    S_{D}^L(x;S)=-\sum_{a=1}^2\int\text{d}^2 {k}_{\perp}\lambda_a(x,\vec{k}_{\perp};S)\operatorname{log}\bigg[\frac{8\pi^3}{d_\text{c}P_0^+V}\lambda_a(x,\vec{k}_{\perp};S)\bigg],
\end{equation}
and the transverse entropy density
\begin{equation}
    S_{D}^T(k_\perp;S)=-\sum_{a=1}^2\int\text{d}x\int_0^{2\pi}\text{d}\theta_T\lambda_a(x,\vec{k}_{\perp};S)\operatorname{log}\bigg[\frac{8\pi^3}{d_\text{c}P_0^+V}\lambda_a(x,\vec{k}_{\perp};S)\bigg],
\end{equation}
where $d_c=3$ for a quark and $d_c=8$ for a gluon, $k_\perp=|\vec{k}_\perp|$, and $\theta_T$ denotes the azimuthal angle of $\vec{k}_\perp$. The integration over $\theta_T$ accounts for the possible azimuthal dependence of the eigenvalues for a general proton spin orientation.

Figures~\ref{fig:longitudinal entropy density} and \ref{fig:transverse entropy density} present the longitudinal and transverse momentum distributions of the entanglement entropy for longitudinal and transverse proton polarizations, respectively. The two sets of distributions are nearly identical, indicating that the momentum-space entropy-density profiles are almost independent of the proton spin orientation. Since longitudinal zero modes are excluded from the present BLFQ basis, the longitudinal entropy densities are shown only over the accessible finite-$x$ region. In the three-body truncation, the single $u$ quark and $d$ quark distributions exhibit similar momentum-space profiles, with broad support at small and intermediate $x$ and comparable transverse-momentum dependence. In the four-body truncation, the longitudinal distributions show more pronounced differences among the partonic subsystems. The $d$ quark entropy density exhibits a distinct structure in the accessible small-$x$ region, while the single $u$ quark distribution is smoother and broader; the gluon contribution is also concentrated mainly at small and intermediate $x$. Such structures suggest that richer small-$x$ features may emerge when additional gluonic and sea-quark Fock sectors are included. In the transverse direction, the two quark distributions nearly overlap, whereas the gluon distribution is broader and extends to larger $k_\perp$. Thus, the differences between the two quark flavors are more pronounced in the longitudinal than in the transverse momentum distributions.

For both the $d$ quark and the extracted $u$ quark, the total entanglement entropy is recovered by integrating $S_D^L(x)$ over $x$ or $k_\perp S_D^T(k_\perp)$ over $k_\perp$. For the gluon, however, the momentum-dependent densities describe only the one-gluon block associated with the $\ket{uudg}$ sector. The momentum-independent no-gluon contribution from the $\ket{uud}$ sector must therefore be added separately:
\begin{equation}\label{eq:Sg_entropy_density}
    S_g=-I_{uud}\log I_{uud}+\int_0^1 \dd x\, S_{D,g}^{L}(x)=-I_{uud}\log I_{uud}+\int_0^{\infty} k_\perp\dd {k}_\perp\, S_{D,g}^{T}(k_\perp).
\end{equation}

\section{Gauge structure of partonic entanglement}\label{sec:gauge_structure}

The entanglement entropies above are defined through the partial-trace and extraction-based constructions in the light-cone gauge $A^+=0$, in which the dynamical gluon degrees of freedom are represented by physical transverse polarizations \cite{Brodsky:1997de,Burkardt:1995ct,Heinzl:2000ht}.
As shown in Sec.~\ref{sec:formalism}, these constructions generate no explicit Wilson lines, so the corresponding correlators are gauge-link-free. Since Gauss's law makes a gauge-invariant factorization of the physical Hilbert space nontrivial \cite{Donnelly:2011hn,Casini:2013rba,Ghosh:2015iwa,Donnelly:2016auv}, the construction is tied to this gauge-fixed Fock representation. In particular, the present Fock-space truncations do not explicitly resolve all soft gauge-field degrees of freedom associated with the partonic color charges. The correlations between these degrees of freedom and the explicit partons may provide additional contributions to the entanglement structure of the proton.

One possibility to incorporate such correlations is to dress the quark with a Wilson line \cite{Mandelstam:1962mi}, $Q_{\mathcal C}(z)=\mathcal W_{\mathcal C}(z_\star,z)\,q(z)$, so that the corresponding gauge-invariant bilocal operator can be written as
\begin{equation}
    \overline Q_{\mathcal C}(0)\,\Gamma\,Q_{\mathcal C}(z)
    =\bar q(0)\,\Gamma\,
    \mathcal W_{\mathcal C}(0,z_\star)\,
    \mathcal W_{\mathcal C}(z_\star,z)\,q(z).
\end{equation}
By appropriately extending the Wilson-line paths to light-cone infinity, including the transverse connection, one obtains the staple-dressed field $Q_{[\pm]}(z)=\mathcal W_{[\pm]}(\pm\infty^-,z)\,q(z)$, whose bilocal correlator corresponds to the unsubtracted staple-link TMD correlator. However, the staple geometry depends on the scattering process, and its transverse gauge link in the light-cone gauge is sensitive to the boundary conditions at light-cone infinity \cite{Scheihing-Hitschfeld:2022xqx}. Moreover, the ultraviolet and rapidity divergences of the staple operator require an appropriate renormalization and soft subtraction, complicating its interpretation in terms of a normalized reduced density matrix \cite{Ji:2002aa,Belitsky:2002sm,Boussarie:2023izj, Collins:2011zzd,Aybat:2011zv, Echevarria:2011epo,Echevarria:2012js}.

Motivated by the Faddeev--Kulish construction of dressed states \cite{Kulish:1970ut,Chung:1965zza,Kibble:1968oug}, a potentially useful effective description of the soft gauge fields associated with partonic color charges is provided by a coherent-state model. Integrating the light-front Gauss law over $x^-$, with appropriate boundary conditions on the longitudinal field strength, relates the discontinuity of the transverse gauge field to the integrated color charge density \cite{Ji:2002aa,Belitsky:2002sm},
\begin{equation}
    \nabla_\perp\cdot
    \bigl[
        \vec A_\perp^{a}(\infty^-,\vec x_\perp)
        -\vec A_\perp^{a}(-\infty^-,\vec x_\perp)
    \bigr]
    =-g\rho_\perp^a(\vec x_\perp),
\end{equation}
where
\begin{equation}
    \rho_\perp^a(\vec x_\perp)= \int_{-\infty}^{\infty}\dd x^-\,J^{+,a}_{\text{tot}}(x^-,\vec x_\perp)
\end{equation}
is the integrated effective color charge density, with the gluonic contribution included in $J^{+,a}_{\text{tot}}$. In a linearized approximation, a solution for an isolated eikonal color source $T^a$ at $\vec b_\perp$ is given by the Weizs\"acker--Williams field,
\begin{equation}
    \vec A_\perp^{a}(\infty^-,\vec x_\perp)-\vec A_\perp^{a}(-\infty^-,\vec x_\perp)=-\frac{gT^a(\vec x_\perp-\vec b_\perp)}{2\pi|\vec x_\perp-\vec b_\perp|^2}.
\end{equation}
Neglecting non-Abelian correlations within the soft cloud, we model the associated gauge fields by a coherent state
$|A_{\rm soft}(\vec b_\perp)\rangle=U_{\rm soft}(\vec b_\perp)|0\rangle$,
\begin{equation}
    U_{\rm soft}(\vec b_\perp)
    =\exp\Bigl[
    \int_{\rm soft}
    \frac{\dd k^+\dd^2k_\perp}{(2\pi)^3\,2k^+}
    \sum_{\lambda,a}
    \bigl(
        \alpha^{a}_{\lambda}(k;\vec b_\perp)\,
        a^{a\dagger}_\lambda(k)-\text{h.c.}
    \bigr)
    \Bigr],
\end{equation}
whose displacement is motivated by the above transverse field,
\begin{equation}
    \alpha^{a}_{\lambda}\propto t^a\,e^{-i\vec k_\perp\cdot\vec b_\perp}\,\frac{\vec k_\perp\cdot\vec\epsilon^{\,*}_{\perp\lambda}}{k_\perp^2}.
\end{equation}
Here, $t^a$ denotes an effective classical color charge, with $\sum_a t^at^a=C_F$, representing the color factor in the independent-emission approximation. The corresponding leading-order eikonal gluon spectrum is\cite{Gonzo:2019fai,Lavelle:1995ty,Collins:2011zzd},
\begin{equation}
    \dd N_g=\frac{\alpha_s C_F}{\pi}\frac{\dd x_g}{x_g}\frac{\dd k_\perp^2}{k_\perp^2}.
\end{equation}
Assuming that the soft cloud associated with the retained quark depends only on its transverse position, tracing out the cloud together with the spectators multiplies the reduced density matrix in transverse-coordinate space by the overlap of two displaced clouds,
\begin{equation}\label{eq:soft_decoherence_kernel}
    D(\vec z_\perp)
    =\langle A_{\rm soft}(\vec b_\perp')
    |A_{\rm soft}(\vec b_\perp)\rangle
    =e^{-S_{\rm soft}(z_\perp)},
    \qquad
    \vec z_\perp=\vec b_\perp-\vec b_\perp',
\end{equation}
with
\begin{equation}
    S_{\rm soft}(z_\perp)
    =\frac{2\alpha_s C_F}{\pi}
    \int_{\rm soft}\frac{\dd x_g}{x_g}
    \int_0^{\mu_{\text{UV}}}
    \frac{\dd k_\perp}{k_\perp}
    \bigl[1-J_0(k_\perp z_\perp)\bigr],
\end{equation}
where the longitudinal integration is restricted to a finite soft region and $\mu_{\text{UV}}$ denotes the upper transverse momentum cutoff of the soft cloud. An analogous expression with $C_F\to C_A$ may be considered for an isolated gluon color source.

Within this approximation, the dressed reduced density matrix is related to the original one through
$\rho^{\text{dressed}}(\vec b_\perp,\vec b_\perp')
=D(\vec b_\perp-\vec b_\perp')\,
\rho^{\text{bare}}(\vec b_\perp,\vec b_\perp')$.
Since $D$ is the overlap of normalized coherent states, this map defines a completely positive, trace-preserving, and unital quantum channel in the regularized Hilbert space. For the color-independent kernel considered here, the color contribution to the quark entanglement entropy remains unchanged, while the momentum-spin density matrix becomes no less mixed. Consequently,
\begin{equation}\label{eq:soft_entropy_shift}
    \Delta S_{\text{soft}}
    \equiv S\bigl(\rho^{\text{dressed}}\bigr)
    -S\bigl(\rho^{\text{bare}}\bigr)
    \ge 0.
\end{equation}
In momentum space, the multiplicative factor $D(\vec z_\perp)$ gives rise to a convolution. For a given soft-gluon kernel and normalized reduced density matrices evaluated with the same box regularization, the explicit box-volume contribution $\ln(P_0^+V/8\pi^3)$ cancels in $\Delta S_{\text{soft}}$. For $\mu_{\text{UV}}z_\perp\gg1$, $S_{\rm soft}(z_\perp)$ exhibits a logarithmic transverse-separation dependence reminiscent of the perturbative Collins--Soper kernel \cite{Collins:2011zzd}. A quantitative determination of the entropy shift requires a consistent prescription for the longitudinal soft region and its separation from the partonic degrees of freedom already included in the LFWFs.

Several qualifications of this model are in order. In addition to the non-Abelian correlations neglected in the coherent-state approximation, the soft fields of a color-singlet proton generally involve correlations among different partonic color sources. Moreover, a gauge-invariant partition requires a consistent assignment of the associated gauge-field degrees of freedom to the retained subsystem and its complement, introducing a dressing or subsystem-definition dependence analogous to that encountered in spatial bipartitions of gauge theories \cite{Donnelly:2011hn,Casini:2013rba,Ghosh:2015iwa,Donnelly:2016auv}. Related soft-field dressings have been studied as a source of hard-soft entanglement in QED \cite{Carney:2017jut,Carney:2017oxp,Grignani:2016igg,Tomaras:2019sjq,Irakleous:2021ggq}. The above construction thus suggests a promising route toward incorporating soft-gluon correlations into the present entanglement framework, whose extension to a nonperturbative, gauge-invariant description of the proton deserves further investigation.

\section{Summary and outlook}\label{sec:summary}
In this work, we systematically investigated partonic entanglement within the proton in the $(3+1)$-dimensional light-front Hamiltonian framework. Starting from the proton Fock-state representation in the light-cone gauge, we constructed the reduced density matrices of the $d$ quark and gluon subsystems through direct partial traces, and that of a single $u$ quark through an extraction operator. In the narrow wave packet limit, these reduced density matrices become diagonal in momentum space, 
while their remaining spin or polarization structures can be expressed in terms of quark-quark and gluon-gluon correlators. This establishes a direct connection between the corresponding partonic entanglement entropies and the leading-twist $T$-even proton TMDs within the present framework.
 The continuous-variable entropy was regularized consistently with the finite BLFQ basis by relating its infrared parameters to the longitudinal and transverse basis resolutions.

Using proton TMDs obtained from BLFQ calculations in the three- and four-body Fock sector truncations, we evaluated the eigenvalue distributions of the parton spin and polarization density matrices, the corresponding entanglement entropies, and their momentum-space densities. The results exhibit clear differences among the partonic subsystems, together with a moderate dependence of the total entropies on the proton spin orientation. The entropy densities resolve these differences in longitudinal and transverse momentum space and show nearly identical profiles for longitudinal and transverse proton polarization.

We have also discussed two aspects of the present partonic entanglement construction. First, the entanglement of an extracted $u$ quark must be distinguished from that of the entire $u$ quark species, which involves genuine two-particle momentum and color correlations beyond ordinary one-body TMDs. While the latter requires a multiparton reduced density matrix, the extraction-based construction enables the entanglement entropy of a single $u$ quark to be expressed directly in terms of the corresponding TMDs. Second, we have discussed the gauge structure of the present partonic construction and explored a coherent-state approach to incorporating soft-gluon correlations. The associated decoherence channel yields a nonnegative entropy shift within the assumed dressing framework.

Several directions naturally follow from the present study. Extending the Fock-space content to include additional gluons and sea-quark pairs would allow increasingly rich multiparton correlations and small-$x$ dynamics to be incorporated into the entanglement structure \cite{Xu:2024sjt,Vary:2025yqo,Hentschinski:2024gaa}.  A complementary direction is to investigate quantitatively the effects of the soft-gluon decoherence kernel introduced in Sec.~\ref{sec:gauge_structure} on the partonic entanglement entropies obtained from BLFQ, and to further develop the dressed-parton formulation toward a gauge-invariant characterization of partonic entanglement.

The framework developed here can also be explored beyond a particular light-front Hamiltonian realization. Applying the same density matrix and TMD based analysis to other nonperturbative approaches would allow the model dependence of the entanglement structure to be investigated. With a consistent treatment of the corresponding gauge and factorization structures, phenomenological or experimentally extracted parton distributions may further provide a route toward constraining partonic entanglement from data \cite{Kharzeev:2021yyf,H1:2020zpd,Hentschinski:2022rsa}. Finally, extending the analysis to other quantum information measures, such as the entanglement spectrum, Rényi entropies, mutual information, or mixed-state entanglement measures, may reveal correlations that are not fully characterized by the von Neumann entropy alone \cite{Liu:2022qqf,Dumitru:2023qee,Florio:2023mzk}. Together, these developments would help establish quantum information observables as a complementary language for describing the internal quantum structure of hadrons.

\section*{Acknowledgements}

The authors wish to thank Zhimin Zhu, Hongyao Yu, Siqi Xu, and Xingbo Zhao for providing the proton TMDs from BLFQ framework.  
This work was supported in part by the Chinese Academy of Sciences under Grant No.~YSBR-101. 

\appendix
\section{LFWF representation of parton spin density matrices}\label{sec:appendix 1}

In this appendix, we present the explicit LFWF representations of the $d$ quark and single $u$ quark spin density matrices and the gluon polarization density matrix introduced in Secs.~\ref{sec:parton density matrix} and \ref{sec:single_u_quark}. The indices $i=1,2$ label the two $u$ quarks, while $i=3$ and $4$ refer to the $d$ quark and the gluon, respectively. Substituting the three- and four-body Fock-state expansions into the partial-trace definition in Eq.~(\ref{eqn:reduced matrix}) and the extraction-based construction in Eq.~(\ref{eqn:single u reduced matrix}), one obtains the following overlap representations.

For the $d$ quark, the spin density matrix is,
\begin{multline}
    \varrho^d_{s's}(x,\vec k_\perp;S)=\frac{1}{2}\sum_{s_1,s_2}\int[\dd x_i\dd^2  k_{i\perp}]_3\psi_{s_1s_2s'}(\{x_i,k_{i\perp}\}_3;S)\psi^*_{s_1s_2s}(\{x_i,k_{i\perp}\}_3;S)\delta(x-x_3)\delta^2(\vec k_\perp-\vec k_{3\perp})\\
    +\frac{1}{2}\sum_{s_1,s_2,\lambda}\int[\dd x_i\dd^2  k_{i\perp}]_4\Big(\psi^{+}_{s_1s_2s'\lambda}(\{x_i,k_{i\perp}\}_4;S)\psi^{+*}_{s_1s_2s\lambda}(\{x_i,k_{i\perp}\}_4;S)+\\
    \psi^{-}_{s_1s_2s'\lambda}(\{x_i,k_{i\perp}\}_4;S)\psi^{-*}_{s_1s_2s\lambda}(\{x_i,k_{i\perp}\}_4;S)\Big)\delta(x-x_3)\delta^2(\vec k_\perp-\vec k_{3\perp}),
\end{multline}

For an extracted $u$ quark, the spin density matrix is given by
\begin{multline}\label{eqn:A2}
    \varrho^{u}_{s's}(x,\vec k_\perp;S)=\frac{1}{2}\sum_{s_2,s_3}\int[\dd x_i\dd^2  k_{i\perp}]_3\psi_{s's_2s_3}(\{x_i,k_{i\perp}\}_3;S)\psi^*_{ss_2s_3}(\{x_i,k_{i\perp}\}_3;S)\delta(x-x_1)\delta^2(\vec k_\perp-\vec k_{1\perp})\\
    +\frac{1}{2}\sum_{s_2,s_3,\lambda}\int[\dd x_i\dd^2  k_{i\perp}]_4\Big(\psi^{+}_{s's_2s_3\lambda}(\{x_i,k_{i\perp}\}_4;S)\psi^{+*}_{ss_2s_3\lambda}(\{x_i,k_{i\perp}\}_4;S)+\\
    \psi^{-}_{s's_2s_3\lambda}(\{x_i,k_{i\perp}\}_4;S)\psi^{-*}_{ss_2s_3\lambda}(\{x_i,k_{i\perp}\}_4;S)\Big)\delta(x-x_1)\delta^2(\vec k_\perp-\vec k_{1\perp}).
\end{multline}

In the above equations, the first term originates from the three-body $\ket{uud}$ sector, whereas the second term arises from the four-body $\ket{uudg}$ sector. Owing to the exchange antisymmetry of the two identical $u$ quarks, their contributions to the extraction-based density matrix are equivalent. Consequently, Eq.~(\ref{eqn:A2}) can be expressed in terms of either the first or the second quark label, without distinguishing the two identical quarks physically. 
These LFWF overlap expressions are in one-to-one correspondence with the quark-quark correlators used in Sec.~\ref{sec:formalism}.

The gluon appears only in the four-body $|uudg\rangle$ sector. Accordingly, only this Fock sector contributes to the one-gluon block of the gluon reduced density matrix. Its polarization density matrix is,
\begin{multline}
    \varrho^g_{\lambda'\lambda}(x,\vec k_\perp;S)=\frac{1}{2}\sum_{s_1,s_2,s_3}\int[\dd x_i\dd^2  k_{i\perp}]_4\Big(\psi^{+}_{s_1s_2s_3\lambda'}(\{x_i,k_{i\perp}\}_4;S)\psi^{+*}_{s_1s_2s_3\lambda}(\{x_i,k_{i\perp}\}_4;S)+\\
    \psi^{-}_{s_1s_2s_3\lambda'}(\{x_i,k_{i\perp}\}_4;S)\psi^{-*}_{s_1s_2s_3\lambda}(\{x_i,k_{i\perp}\}_4;S)\Big)\delta(x-x_4)\delta^2(\vec k_\perp-\vec k_{4\perp}).
\end{multline}

This overlap representation is also in one-to-one correspondence with the gluon-gluon correlators used in Sec.~\ref{sec:formalism}.

The $N$-body light-front phase-space measure used in the above expressions is defined as,
\begin{equation}
    [\dd x_i\dd^2  k_{i\perp}]_N=\bigg[\prod_{i=1}^{N}\frac{\dd x_i}{2x_i}\frac{\dd^2 \vec k_{i\perp}}{(2\pi)^3}\bigg]2(2\pi)^3\delta\bigg(1-\sum_{i=1}^{N} x_i\bigg)\delta^2\bigg(\sum_{i=1}^{N} \vec k_{i\perp}\bigg).
\end{equation}
The longitudinal and transverse $\delta$ functions enforce, respectively, conservation of the total longitudinal momentum fraction and relative transverse momentum within each Fock sector.


\begin{thebibliography}{99}

\bibitem{Gross:2022hyw}
F.~Gross, E.~Klempt, S.~J.~Brodsky, A.~J.~Buras, V.~D.~Burkert, G.~Heinrich, K.~Jakobs, C.~A.~Meyer, K.~Orginos and M.~Strickland, \textit{et al.}
Eur. Phys. J. C \textbf{83}, 1125 (2023)
doi:10.1140/epjc/s10052-023-11949-2
[arXiv:2212.11107 [hep-ph]].

\bibitem{ParticleDataGroup:2024cfk}
S.~Navas \textit{et al.} [Particle Data Group],
Phys. Rev. D \textbf{110}, no.3, 030001 (2024)
doi:10.1103/PhysRevD.110.030001

\bibitem{Boussarie:2023izj}
R.~Boussarie, M.~Burkardt, M.~Constantinou, W.~Detmold, M.~Ebert, M.~Engelhardt, S.~Fleming, L.~Gamberg, X.~Ji and Z.~B.~Kang, \textit{et al.}
[arXiv:2304.03302 [hep-ph]].

\bibitem{Diehl:2003ny}
M.~Diehl,
Phys. Rept. \textbf{388}, 41-277 (2003)
doi:10.1016/j.physrep.2003.08.002
[arXiv:hep-ph/0307382 [hep-ph]].

\bibitem{Cloet:2019wre}
I.~C.~Clo{\"e}t, M.~R.~Dietrich, J.~Arrington, A.~Bazavov, M.~Bishof, A.~Freese, A.~V.~Gorshkov, A.~Grassellino, K.~Hafidi and Z.~Jacob, \textit{et al.}
[arXiv:1903.05453 [nucl-th]].

\bibitem{Afik:2025ejh}
Y.~Afik, F.~Fabbri, M.~Low, L.~Marzola, J.~A.~Aguilar-Saavedra, M.~M.~Altakach, N.~A.~Asbah, Y.~Bai, H.~Banks and A.~J.~Barr, \textit{et al.}
Eur. Phys. J. Plus \textbf{140}, no.9, 855 (2025)
doi:10.1140/epjp/s13360-025-06752-9
[arXiv:2504.00086 [hep-ph]].

\bibitem{Horodecki:2009zz}
R.~Horodecki, P.~Horodecki, M.~Horodecki and K.~Horodecki,
Rev. Mod. Phys. \textbf{81}, 865-942 (2009)
doi:10.1103/RevModPhys.81.865
[arXiv:quant-ph/0702225 [quant-ph]].

\bibitem{Kharzeev:2021nzh}
D.~E.~Kharzeev,
Phil. Trans. A. Math. Phys. Eng. Sci. \textbf{380}, no.2216, 20210063 (2021)
doi:10.1098/rsta.2021.0063
[arXiv:2108.08792 [hep-ph]].

\bibitem{Liu:2018gae}
Y.~Liu and I.~Zahed,
Phys. Rev. D \textbf{100}, no.4, 046005 (2019)
doi:10.1103/PhysRevD.100.046005
[arXiv:1803.09157 [hep-ph]].

\bibitem{Peschanski:2019yah}
R.~Peschanski and S.~Seki,
Phys. Rev. D \textbf{100}, no.7, 076012 (2019)
doi:10.1103/PhysRevD.100.076012
[arXiv:1906.09696 [hep-th]].

\bibitem{Cervera-Lierta:2017tdt}
A.~Cervera-Lierta, J.~I.~Latorre, J.~Rojo and L.~Rottoli,
SciPost Phys. \textbf{3}, 036 (2017)
doi:10.21468/SciPostPhys.3.5.036
[arXiv:1703.02989 [hep-th]].

\bibitem{Liu:2022ohy}
Y.~Liu, M.~A.~Nowak and I.~Zahed,
Phys. Rev. D \textbf{105}, no.11, 114027 (2022)
doi:10.1103/PhysRevD.105.114027
[arXiv:2202.02612 [hep-ph]].

\bibitem{Liu:2022hto}
Y.~Liu, M.~A.~Nowak and I.~Zahed,
Phys. Rev. D \textbf{105}, no.11, 114028 (2022)
doi:10.1103/PhysRevD.105.114028
[arXiv:2203.00739 [hep-ph]].

\bibitem{Liu:2022qqf}
Y.~Liu, M.~A.~Nowak and I.~Zahed,
Phys. Rev. D \textbf{107}, no.5, 054010 (2023)
doi:10.1103/PhysRevD.107.054010
[arXiv:2205.06724 [hep-ph]].

\bibitem{Liu:2023zno}
Y.~Liu, M.~A.~Nowak and I.~Zahed,
Phys. Rev. D \textbf{108}, no.9, 094025 (2023)
doi:10.1103/PhysRevD.108.094025
[arXiv:2301.06154 [hep-ph]].

\bibitem{Dosch:2023bxj}
H.~G.~Dosch, G.~F.~de Teramond and S.~J.~Brodsky,
Phys. Lett. B \textbf{850}, 138521 (2024)
doi:10.1016/j.physletb.2024.138521
[arXiv:2304.14207 [hep-ph]].

\bibitem{Ehlers:2022oal}
P.~J.~Ehlers,
Annals Phys. \textbf{452}, 169290 (2023)
doi:10.1016/j.aop.2023.169290
[arXiv:2209.09867 [hep-ph]].

\bibitem{Ehlers:2022oke}
P.~J.~Ehlers,
``Entanglement between Quarks in Hadrons,'' Ph.D. thesis

\bibitem{Grieninger:2023ufa}
S.~Grieninger, K.~Ikeda, D.~E.~Kharzeev and I.~Zahed,
Phys. Rev. D \textbf{109}, no.1, 016023 (2024)
doi:10.1103/PhysRevD.109.016023
[arXiv:2312.03172 [hep-th]].

\bibitem{Florio:2023mzk}
A.~Florio,
Phys. Rev. D \textbf{109}, no.7, L071501 (2024)
doi:10.1103/PhysRevD.109.L071501
[arXiv:2312.05298 [hep-th]].

\bibitem{Florio:2025xup}
A.~Florio and S.~Murciano,
Phys. Rev. D \textbf{113}, no.9, L091901 (2026)
doi:10.1103/q386-v4ch
[arXiv:2511.01966 [hep-th]].

\bibitem{Ozzello:2025tfu}
Z.~Ozzello and Y.~Meurice,
Phys. Rev. D \textbf{113}, no.7, 074504 (2026)
doi:10.1103/xkbs-csh1
[arXiv:2507.14422 [quant-ph]].

\bibitem{Beane:2019loz}
S.~R.~Beane and P.~Ehlers,
Mod. Phys. Lett. A \textbf{35}, no.08, 2050048 (2019)
doi:10.1142/S0217732320500480
[arXiv:1905.03295 [hep-ph]].

\bibitem{Feal:2020myr}
X.~Feal, C.~Pajares and R.~Vazquez,
Phys. Rev. C \textbf{104}, no.4, 044904 (2021)
doi:10.1103/PhysRevC.104.044904
[arXiv:2012.02894 [hep-ph]].

\bibitem{CarrascoMillan:2018ufj}
P.~Carrasco Mill{\'a}n, M.~{\'A}.~Garc{\'\i}a-Ferrero, F.~J.~Llanes-Estrada, A.~Porras Riojano and E.~M.~S{\'a}nchez Garc{\'\i}a,
Nucl. Phys. B \textbf{930}, 583-596 (2018)
doi:10.1016/j.nuclphysb.2018.04.003
[arXiv:1802.05487 [hep-ph]].

\bibitem{Benito-Calvino:2022kqa}
G.~Benito-Calvi{\~n}o, J.~Garc{\'\i}a-Olivares and F.~J.~Llanes-Estrada,
Nucl. Phys. A \textbf{1036}, 122670 (2023)
doi:10.1016/j.nuclphysa.2023.122670
[arXiv:2209.13225 [hep-ph]].

\bibitem{Galvez-Viruet:2025rmy}
J.~J.~G{\'a}lvez-Viruet, F.~J.~Llanes-Estrada, N.~M.~de Arenaza, M.~G{\'o}mez-Rocha and T.~J.~Hobbs,
Phys. Rev. D \textbf{114}, no.5, 054021 (2026)
doi:10.1103/4grj-x7xv
[arXiv:2510.18869 [hep-ph]].

\bibitem{Dumitru:2022tud}
A.~Dumitru and E.~Kolbusz,
Phys. Rev. D \textbf{105}, 074030 (2022)
doi:10.1103/PhysRevD.105.074030
[arXiv:2202.01803 [hep-ph]].

\bibitem{Dumitru:2023qee}
A.~Dumitru, A.~Kovner and V.~V.~Skokov,
Phys. Rev. D \textbf{108}, no.1, 014014 (2023)
doi:10.1103/PhysRevD.108.014014
[arXiv:2304.08564 [hep-ph]].

\bibitem{Dumitru:2023fih}
A.~Dumitru and E.~Kolbusz,
Phys. Rev. D \textbf{108}, no.3, 034011 (2023)
doi:10.1103/PhysRevD.108.034011
[arXiv:2303.07408 [hep-ph]].

\bibitem{Qian:2024fqf}
C.~Qian, S.~Xu, Y.~G.~Yang and X.~Zhao,
Phys. Rev. D \textbf{112}, no.1, 014004 (2025)
doi:10.1103/wlm7-x1wn
[arXiv:2412.11860 [hep-ph]].

\bibitem{Dumitru:2025bib}
A.~Dumitru and E.~Kolbusz,
Phys. Rev. D \textbf{111}, no.11, 114033 (2025)
doi:10.1103/ngdx-pc85
[arXiv:2501.12312 [hep-ph]].

\bibitem{Kolbusz:2025vhh}
E.~Kolbusz,

\bibitem{Agrawal:2025yoe}
S.~Agrawal and R.~Abir,
Phys. Lett. B \textbf{868}, 139802 (2025)
doi:10.1016/j.physletb.2025.139802
[arXiv:2505.21048 [hep-ph]].

\bibitem{Qian:2026aoh}
C.~Qian, S.~Xu, Y.~G.~Yang and X.~Zhao,
Phys. Rev. D \textbf{114}, no.9, 096003 (2026)
doi:10.1103/29wm-ycwp
[arXiv:2603.16681 [hep-ph]].

\bibitem{Kharzeev:2017qzs}
D.~E.~Kharzeev and E.~M.~Levin,
Phys. Rev. D \textbf{95}, no.11, 114008 (2017)
doi:10.1103/PhysRevD.95.114008
[arXiv:1702.03489 [hep-ph]].

\bibitem{Hagiwara:2017uaz}
Y.~Hagiwara, Y.~Hatta, B.~W.~Xiao and F.~Yuan,
Phys. Rev. D \textbf{97}, no.9, 094029 (2018)
doi:10.1103/PhysRevD.97.094029
[arXiv:1801.00087 [hep-ph]].

\bibitem{Ramos:2020kaj}
G.~S.~Ramos and M.~V.~T.~Machado,
Phys. Rev. D \textbf{101}, no.7, 074040 (2020)
doi:10.1103/PhysRevD.101.074040
[arXiv:2003.05008 [hep-ph]].

\bibitem{Kharzeev:2021yyf}
D.~E.~Kharzeev and E.~Levin,
Phys. Rev. D \textbf{104}, no.3, L031503 (2021)
doi:10.1103/PhysRevD.104.L031503
[arXiv:2102.09773 [hep-ph]].

\bibitem{Boroun:2025oyo}
G.~R.~Boroun,
Phys. Lett. B \textbf{880}, 140848 (2026)
doi:10.1016/j.physletb.2026.140848
[arXiv:2511.18285 [hep-ph]].

\bibitem{Armesto:2019mna}
N.~Armesto, F.~Dominguez, A.~Kovner, M.~Lublinsky and V.~Skokov,
JHEP \textbf{05}, 025 (2019)
doi:10.1007/JHEP05(2019)025
[arXiv:1901.08080 [hep-ph]].

\bibitem{Duan:2023zke}
H.~Duan,
``Quantum Information Perspective on High Energy Hadron Wave Function: Entanglement and Correlations.,''
Ph.D. thesis

\bibitem{Duan:2020jkz}
H.~Duan, C.~Akkaya, A.~Kovner and V.~V.~Skokov,
Phys. Rev. D \textbf{101}, no.3, 036017 (2020)
doi:10.1103/PhysRevD.101.036017
[arXiv:2001.01726 [hep-ph]].

\bibitem{Tu:2019ouv}
Z.~Tu, D.~E.~Kharzeev and T.~Ullrich,
Phys. Rev. Lett. \textbf{124}, no.6, 062001 (2020)
doi:10.1103/PhysRevLett.124.062001
[arXiv:1904.11974 [hep-ph]].

\bibitem{Gotsman:2020bjc}
E.~Gotsman and E.~Levin,
Phys. Rev. D \textbf{102}, no.7, 074008 (2020)
doi:10.1103/PhysRevD.102.074008
[arXiv:2006.11793 [hep-ph]].

\bibitem{Levin:2024wtl}
E.~Levin,
Phys. Rev. D \textbf{111}, no.1, 016019 (2025)
doi:10.1103/PhysRevD.111.016019
[arXiv:2412.02504 [hep-ph]].

\bibitem{Kutak:2025tsx}
K.~Kutak and S.~L{\"o}k{\"o}s,
Phys. Rev. D \textbf{112}, no.9, 096017 (2025)
doi:10.1103/23wn-66np
[arXiv:2509.07898 [hep-ph]].

\bibitem{Hentschinski:2025pyq}
M.~Hentschinski, H.~Jung and K.~Kutak,
Phys. Rev. D \textbf{113}, no.5, 054024 (2026)
doi:10.1103/q8s9-kd9s
[arXiv:2509.03400 [hep-ph]].

\bibitem{Kovner:2018rbf}
A.~Kovner, M.~Lublinsky and M.~Serino,
Phys. Lett. B \textbf{792}, 4-15 (2019)
doi:10.1016/j.physletb.2018.10.043
[arXiv:1806.01089 [hep-ph]].

\bibitem{Zhang:2021hra}
K.~Zhang, K.~Hao, D.~Kharzeev and V.~Korepin,
Phys. Rev. D \textbf{105}, no.1, 014002 (2022)
doi:10.1103/PhysRevD.105.014002
[arXiv:2110.04881 [quant-ph]].

\bibitem{Gursoy:2023hge}
U.~G{\"u}rsoy, D.~E.~Kharzeev and J.~F.~Pedraza,
Phys. Rev. D \textbf{110}, no.7, 074008 (2024)
doi:10.1103/PhysRevD.110.074008
[arXiv:2306.16145 [hep-th]].

\bibitem{Hentschinski:2024gaa}
M.~Hentschinski, D.~E.~Kharzeev, K.~Kutak and Z.~Tu,
Rept. Prog. Phys. \textbf{87}, no.12, 120501 (2024)
doi:10.1088/1361-6633/ad910b
[arXiv:2408.01259 [hep-ph]].

\bibitem{Grieninger:2025wxg}
S.~Grieninger, K.~Hao, D.~E.~Kharzeev and V.~Korepin,
Phys. Rev. D \textbf{113}, no.9, 094030 (2026)
doi:10.1103/fvfm-hxpk
[arXiv:2508.21643 [hep-ph]].

\bibitem{Ramos:2025tge}
G.~S.~Ramos, L.~S.~Moriggi and M.~V.~T.~Machado,
Phys. Lett. B \textbf{868}, 139737 (2025)
doi:10.1016/j.physletb.2025.139737
[arXiv:2507.09349 [hep-ph]].

\bibitem{Datta:2024hpn}
J.~Datta, A.~Deshpande, D.~E.~Kharzeev, C.~J.~Na{\"\i}m and Z.~Tu,
Phys. Rev. Lett. \textbf{134}, no.11, 111902 (2025)
doi:10.1103/PhysRevLett.134.111902
[arXiv:2410.22331 [hep-ph]].

\bibitem{Kutak:2025syp}
K.~Kutak and M.~Prasza{\l}owicz,
Eur. Phys. J. C \textbf{85}, no.10, 1215 (2025)
doi:10.1140/epjc/s10052-025-14981-6
[arXiv:2508.13781 [hep-ph]].

\bibitem{Kutak:2025awi}
K.~Kutak and M.~Prasza{\l}owicz,
PoS \textbf{QCDEX2025}, 029 (2026)
doi:10.22323/1.508.0029
[arXiv:2511.17288 [hep-ph]].

\bibitem{Asadi:2022vbl}
P.~Asadi and V.~Vaidya,
Phys. Rev. D \textbf{107}, no.5, 054028 (2023)
doi:10.1103/PhysRevD.107.054028
[arXiv:2211.14333 [nucl-th]].

\bibitem{Asadi:2023bat}
P.~Asadi and V.~Vaidya,
Phys. Rev. D \textbf{108}, no.1, 014036 (2023)
doi:10.1103/PhysRevD.108.014036
[arXiv:2301.03611 [hep-th]].

\bibitem{Hatta:2024lbw}
Y.~Hatta and J.~Montgomery,
Phys. Rev. D \textbf{111}, no.1, 014024 (2025)
doi:10.1103/PhysRevD.111.014024
[arXiv:2410.16082 [hep-ph]].

\bibitem{Hentschinski:2022rsa}
M.~Hentschinski, K.~Kutak and R.~Straka,
Eur. Phys. J. C \textbf{82}, no.12, 1147 (2022)
doi:10.1140/epjc/s10052-022-11122-1
[arXiv:2207.09430 [hep-ph]].

\bibitem{Hentschinski:2023izh}
M.~Hentschinski, D.~E.~Kharzeev, K.~Kutak and Z.~Tu,
Phys. Rev. Lett. \textbf{131}, no.24, 241901 (2023)
doi:10.1103/PhysRevLett.131.241901
[arXiv:2305.03069 [hep-ph]].

\bibitem{H1:2020zpd}
V.~Andreev \textit{et al.} [H1],
Eur. Phys. J. C \textbf{81}, no.3, 212 (2021)
doi:10.1140/epjc/s10052-021-08896-1
[arXiv:2011.01812 [hep-ex]].

\bibitem{Bloss:2025ywh}
H.~Bloss, B.~Kriesten and T.~J.~Hobbs,
Phys. Lett. B \textbf{868}, 139814 (2025)
doi:10.1016/j.physletb.2025.139814
[arXiv:2503.15603 [hep-ph]].

\bibitem{Fucilla:2025kit}
M.~Fucilla and Y.~Hatta,
Phys. Rev. D \textbf{113}, no.3, L031504 (2026)
doi:10.1103/gbk8-z3dd
[arXiv:2509.05267 [hep-ph]].

\bibitem{Qi:2025onf}
W.~Qi, Z.~Guo and B.~W.~Xiao,
Phys. Rev. D \textbf{113}, no.5, 054048 (2026)
doi:10.1103/6ycn-x3yj
[arXiv:2506.12889 [hep-ph]].

\bibitem{Hatta:2025obw}
Y.~Hatta and J.~Schoenleber,
Phys. Rev. D \textbf{113}, no.9, 094016 (2026)
doi:10.1103/qdb2-k2nh
[arXiv:2511.04537 [hep-ph]].

\bibitem{Fucilla:2026mkg}
M.~Fucilla, Y.~Hatta and B.~W.~Xiao,
Phys. Rev. D \textbf{114}, no.3, 034031 (2026)
doi:10.1103/6c93-2tgg
[arXiv:2604.11697 [hep-ph]].

\bibitem{Cheng:2025zaw}
K.~Cheng, T.~Han and S.~Trifinopoulos,
Phys. Rev. D \textbf{114}, no.5, L051301 (2026)
doi:10.1103/xytf-nhkh
[arXiv:2510.23773 [hep-ph]].

\bibitem{Cao:2025qua}
Q.~H.~Cao, G.~Li, X.~K.~Wen and B.~Yan,
Rept. Prog. Phys. \textbf{89}, no.8, 080501 (2026)
doi:10.1088/1361-6633/ae8932
[arXiv:2509.18276 [hep-ph]].

\bibitem{Zhang:2025ean}
W.~Zhang, W.~Qian, Y.~Zhou, Y.~Li and Q.~Wang,
JHEP \textbf{07}, 061 (2026)
doi:10.1007/JHEP07(2026)061
[arXiv:2512.21228 [hep-ph]].

\bibitem{Zhang:2026pff}
W.~Zhang, Y.~Zhou, Y.~Li and Q.~Wang,
[arXiv:2607.24068 [hep-ph]].

\bibitem{Susskind:1967rg}
L.~Susskind,
Phys. Rev. \textbf{165}, 1535-1546 (1968)
doi:10.1103/PhysRev.165.1535

\bibitem{Kogut:1972di}
J.~B.~Kogut and L.~Susskind,
Phys. Rept. \textbf{8}, 75-172 (1973)
doi:10.1016/0370-1573(73)90009-4

\bibitem{Bacchetta:2006tn}
A.~Bacchetta, M.~Diehl, K.~Goeke, A.~Metz, P.~J.~Mulders and M.~Schlegel,
JHEP \textbf{02}, 093 (2007)
doi:10.1088/1126-6708/2007/02/093
[arXiv:hep-ph/0611265 [hep-ph]].

\bibitem{Goeke:2005hb}
K.~Goeke, A.~Metz and M.~Schlegel,
Phys. Lett. B \textbf{618}, 90-96 (2005)
doi:10.1016/j.physletb.2005.05.037
[arXiv:hep-ph/0504130 [hep-ph]].

\bibitem{Meissner:2009ww}
S.~Meissner, A.~Metz and M.~Schlegel,
JHEP \textbf{08}, 056 (2009)
doi:10.1088/1126-6708/2009/08/056
[arXiv:0906.5323 [hep-ph]].

\bibitem{Buffing:2011mj}
M.~G.~A.~Buffing and P.~J.~Mulders,
JHEP \textbf{07}, 065 (2011)
doi:10.1007/JHEP07(2011)065
[arXiv:1105.4804 [hep-ph]].

\bibitem{Buffing:2013dxa}
M.~G.~A.~Buffing and P.~J.~Mulders,
Phys. Rev. Lett. \textbf{112}, no.9, 092002 (2014)
doi:10.1103/PhysRevLett.112.092002
[arXiv:1309.4681 [hep-ph]].

\bibitem{Buffing:2013kca}
M.~G.~A.~Buffing, A.~Mukherjee and P.~J.~Mulders,
Phys. Rev. D \textbf{88}, 054027 (2013)
doi:10.1103/PhysRevD.88.054027
[arXiv:1306.5897 [hep-ph]].

\bibitem{Bacchetta:2020vty}
A.~Bacchetta, F.~G.~Celiberto, M.~Radici and P.~Taels,
Eur. Phys. J. C \textbf{80}, no.8, 733 (2020)
doi:10.1140/epjc/s10052-020-8327-6
[arXiv:2005.02288 [hep-ph]].

\bibitem{Bacchetta:2024fci}
A.~Bacchetta, F.~G.~Celiberto and M.~Radici,
Eur. Phys. J. C \textbf{84}, no.6, 576 (2024)
doi:10.1140/epjc/s10052-024-12927-y
[arXiv:2402.17556 [hep-ph]].

\bibitem{Mulders:2000sh}
P.~J.~Mulders and J.~Rodrigues,
Phys. Rev. D \textbf{63}, 094021 (2001)
doi:10.1103/PhysRevD.63.094021
[arXiv:hep-ph/0009343 [hep-ph]].

\bibitem{Meissner:2007rx}
S.~Meissner, A.~Metz and K.~Goeke,
Phys. Rev. D \textbf{76}, 034002 (2007)
doi:10.1103/PhysRevD.76.034002
[arXiv:hep-ph/0703176 [hep-ph]].

\bibitem{Brodsky:1997de}
S.~J.~Brodsky, H.~C.~Pauli and S.~S.~Pinsky,
Phys. Rept. \textbf{301}, 299-486 (1998)
doi:10.1016/S0370-1573(97)00089-6
[arXiv:hep-ph/9705477 [hep-ph]].

\bibitem{Vary:2009gt}
J.~P.~Vary, H.~Honkanen, J.~Li, P.~Maris, S.~J.~Brodsky, A.~Harindranath, G.~F.~de Teramond, P.~Sternberg, E.~G.~Ng and C.~Yang,
Phys. Rev. C \textbf{81}, 035205 (2010)
doi:10.1103/PhysRevC.81.035205
[arXiv:0905.1411 [nucl-th]].

\bibitem{Hiller:2016itl}
J.~R.~Hiller,
Prog. Part. Nucl. Phys. \textbf{90}, 75-124 (2016)
doi:10.1016/j.ppnp.2016.06.002
[arXiv:1606.08348 [hep-ph]].

\bibitem{Vary:2025yqo}
J.~P.~Vary \textit{et al.} [BLFQ],
Eur. Phys. J. ST \textbf{235}, no.5, 1557-1598 (2026)
doi:10.1140/epjs/s11734-025-02084-y
[arXiv:2512.08283 [hep-ph]].

\bibitem{Sivers:1989cc}
D.~W.~Sivers,
Phys. Rev. D \textbf{41}, 83 (1990)
doi:10.1103/PhysRevD.41.83

\bibitem{Boer:1997nt}
D.~Boer and P.~J.~Mulders,
Phys. Rev. D \textbf{57}, 5780-5786 (1998)
doi:10.1103/PhysRevD.57.5780
[arXiv:hep-ph/9711485 [hep-ph]].

\bibitem{Avakian:2010br}
H.~Avakian, A.~V.~Efremov, P.~Schweitzer and F.~Yuan,
Phys. Rev. D \textbf{81}, 074035 (2010)
doi:10.1103/PhysRevD.81.074035
[arXiv:1001.5467 [hep-ph]].

\bibitem{Bastami:2020rxn}
S.~Bastami, A.~V.~Efremov, P.~Schweitzer, O.~V.~Teryaev and P.~Zavada,
Phys. Rev. D \textbf{103}, no.1, 014024 (2021)
doi:10.1103/PhysRevD.103.014024
[arXiv:2011.06203 [hep-ph]].

\bibitem{Maji:2017bcz}
T.~Maji and D.~Chakrabarti,
Phys. Rev. D \textbf{95}, no.7, 074009 (2017)
doi:10.1103/PhysRevD.95.074009
[arXiv:1702.04557 [hep-ph]].

\bibitem{Pasquini:2008ax}
B.~Pasquini, S.~Cazzaniga and S.~Boffi,
Phys. Rev. D \textbf{78}, 034025 (2008)
doi:10.1103/PhysRevD.78.034025
[arXiv:0806.2298 [hep-ph]].

\bibitem{Hu:2022ctr}
Z.~Hu \textit{et al.} [BLFQ],
Phys. Lett. B \textbf{833}, 137360 (2022)
doi:10.1016/j.physletb.2022.137360
[arXiv:2205.04714 [hep-ph]].

\bibitem{Zhu:2024awq}
Z.~Zhu \textit{et al.} [BLFQ],
Phys. Lett. B \textbf{855}, 138829 (2024)
doi:10.1016/j.physletb.2024.138829
[arXiv:2404.13720 [hep-ph]].

\bibitem{Yu:2024mxo}
H.~Yu \textit{et al.} [BLFQ],
Phys. Lett. B \textbf{855}, 138831 (2024)
doi:10.1016/j.physletb.2024.138831
[arXiv:2403.06125 [hep-ph]].

\bibitem{Lepage:1980fj}
G.~P.~Lepage and S.~J.~Brodsky,
Phys. Rev. D \textbf{22}, 2157 (1980)
doi:10.1103/PhysRevD.22.2157

\bibitem{Pauli:1985pv}
H.~C.~Pauli and S.~J.~Brodsky,
Phys. Rev. D \textbf{32}, 1993 (1985)
doi:10.1103/PhysRevD.32.1993

\bibitem{Mondal:2019jdg}
C.~Mondal, S.~Xu, J.~Lan, X.~Zhao, Y.~Li, D.~Chakrabarti and J.~P.~Vary,
Phys. Rev. D \textbf{102}, no.1, 016008 (2020)
doi:10.1103/PhysRevD.102.016008
[arXiv:1911.10913 [hep-ph]].

\bibitem{Mondal:2021wfq}
C.~Mondal, J.~Lan, K.~Fu, S.~Xu, Z.~Hu, X.~Zhao and J.~P.~Vary,
SciPost Phys. Proc. \textbf{10}, 036 (2022)
doi:10.21468/SciPostPhysProc.10.036
[arXiv:2109.12921 [hep-ph]].

\bibitem{Xu:2022yxb}
S.~Xu \textit{et al.} [BLFQ],
Phys. Rev. D \textbf{108}, no.9, 094002 (2023)
doi:10.1103/PhysRevD.108.094002
[arXiv:2209.08584 [hep-ph]].

\bibitem{Wiecki:2014ola}
P.~Wiecki, Y.~Li, X.~Zhao, P.~Maris and J.~P.~Vary,
Phys. Rev. D \textbf{91}, no.10, 105009 (2015)
doi:10.1103/PhysRevD.91.105009
[arXiv:1404.6234 [nucl-th]].

\bibitem{Zhao:2014xaa}
X.~Zhao, H.~Honkanen, P.~Maris, J.~P.~Vary and S.~J.~Brodsky,
Phys. Lett. B \textbf{737}, 65-69 (2014)
doi:10.1016/j.physletb.2014.08.020
[arXiv:1402.4195 [nucl-th]].

\bibitem{Burkardt:1995ct}
M.~Burkardt,
Adv. Nucl. Phys. \textbf{23}, 1-74 (1996)
doi:10.1007/0-306-47067-5{\_}1
[arXiv:hep-ph/9505259 [hep-ph]].

\bibitem{Heinzl:2000ht}
T.~Heinzl,
Lect. Notes Phys. \textbf{572}, 55-142 (2001)
doi:10.1007/3-540-45114-5{\_}2
[arXiv:hep-th/0008096 [hep-th]].

\bibitem{Donnelly:2011hn}
W.~Donnelly,
Phys. Rev. D \textbf{85}, 085004 (2012)
doi:10.1103/PhysRevD.85.085004
[arXiv:1109.0036 [hep-th]].

\bibitem{Casini:2013rba}
H.~Casini, M.~Huerta and J.~A.~Rosabal,
Phys. Rev. D \textbf{89}, no.8, 085012 (2014)
doi:10.1103/PhysRevD.89.085012
[arXiv:1312.1183 [hep-th]].

\bibitem{Ghosh:2015iwa}
S.~Ghosh, R.~M.~Soni and S.~P.~Trivedi,
JHEP \textbf{09}, 069 (2015)
doi:10.1007/JHEP09(2015)069
[arXiv:1501.02593 [hep-th]].

\bibitem{Donnelly:2016auv}
W.~Donnelly and L.~Freidel,
JHEP \textbf{09}, 102 (2016)
doi:10.1007/JHEP09(2016)102
[arXiv:1601.04744 [hep-th]].

\bibitem{Mandelstam:1962mi}
S.~Mandelstam,
Annals Phys. \textbf{19}, 1-24 (1962)
doi:10.1016/0003-4916(62)90232-4

\bibitem{Ji:2002aa}
X.~d.~Ji and F.~Yuan,
Phys. Lett. B \textbf{543}, 66-72 (2002)
doi:10.1016/S0370-2693(02)02384-5
[arXiv:hep-ph/0206057 [hep-ph]].

\bibitem{Scheihing-Hitschfeld:2022xqx}
B.~Scheihing-Hitschfeld and X.~Yao,
Phys. Rev. Lett. \textbf{130}, no.5, 5 (2023)
doi:10.1103/PhysRevLett.130.052302
[arXiv:2205.04477 [hep-ph]].

\bibitem{Belitsky:2002sm}
A.~V.~Belitsky, X.~Ji and F.~Yuan,
Nucl. Phys. B \textbf{656}, 165-198 (2003)
doi:10.1016/S0550-3213(03)00121-4
[arXiv:hep-ph/0208038 [hep-ph]].

\bibitem{Collins:2011zzd}
J.~Collins,
Camb. Monogr. Part. Phys. Nucl. Phys. Cosmol. \textbf{32}, 1-624 (2011)
Cambridge University Press, 2011,
ISBN 978-1-009-40184-5, 978-1-009-40183-8, 978-1-009-40182-1
doi:10.1017/9781009401845

\bibitem{Aybat:2011zv}
S.~M.~Aybat and T.~C.~Rogers,
Phys. Rev. D \textbf{83}, 114042 (2011)
doi:10.1103/PhysRevD.83.114042
[arXiv:1101.5057 [hep-ph]].

\bibitem{Echevarria:2011epo}
M.~G.~Echevarria, A.~Idilbi and I.~Scimemi,
JHEP \textbf{07}, 002 (2012)
doi:10.1007/JHEP07(2012)002
[arXiv:1111.4996 [hep-ph]].

\bibitem{Echevarria:2012js}
M.~G.~Echevarr{\'\i}a, A.~Idilbi and I.~Scimemi,
Phys. Lett. B \textbf{726}, 795-801 (2013)
doi:10.1016/j.physletb.2013.09.003
[arXiv:1211.1947 [hep-ph]].

\bibitem{Kulish:1970ut}
P.~P.~Kulish and L.~D.~Faddeev,
Theor. Math. Phys. \textbf{4}, 745 (1970)
doi:10.1007/BF01066485

\bibitem{Chung:1965zza}
V.~Chung,
Phys. Rev. \textbf{140}, B1110-B1122 (1965)
doi:10.1103/PhysRev.140.B1110

\bibitem{Kibble:1968oug}
T.~W.~B.~Kibble,
Phys. Rev. \textbf{173}, 1527-1535 (1968)
doi:10.1103/PhysRev.173.1527

\bibitem{Gonzo:2019fai}
R.~Gonzo, T.~Mc Loughlin, D.~Medrano and A.~Spiering,
Phys. Rev. D \textbf{104}, no.2, 025019 (2021)
doi:10.1103/PhysRevD.104.025019
[arXiv:1906.11763 [hep-th]].

\bibitem{Lavelle:1995ty}
M.~Lavelle and D.~McMullan,
Phys. Rept. \textbf{279}, 1-65 (1997)
doi:10.1016/S0370-1573(96)00019-1
[arXiv:hep-ph/9509344 [hep-ph]].

\bibitem{Carney:2017jut}
D.~Carney, L.~Chaurette, D.~Neuenfeld and G.~W.~Semenoff,
Phys. Rev. Lett. \textbf{119}, no.18, 180502 (2017)
doi:10.1103/PhysRevLett.119.180502
[arXiv:1706.03782 [hep-th]].

\bibitem{Carney:2017oxp}
D.~Carney, L.~Chaurette, D.~Neuenfeld and G.~W.~Semenoff,
Phys. Rev. D \textbf{97}, no.2, 025007 (2018)
doi:10.1103/PhysRevD.97.025007
[arXiv:1710.02531 [hep-th]].

\bibitem{Grignani:2016igg}
G.~Grignani and G.~W.~Semenoff,
Phys. Lett. B \textbf{772}, 699-702 (2017)
doi:10.1016/j.physletb.2017.07.030
[arXiv:1612.08858 [hep-th]].

\bibitem{Tomaras:2019sjq}
T.~N.~Tomaras and N.~Toumbas,
Phys. Rev. D \textbf{101}, no.6, 065006 (2020)
doi:10.1103/PhysRevD.101.065006
[arXiv:1910.07847 [hep-th]].

\bibitem{Irakleous:2021ggq}
A.~Irakleous, T.~N.~Tomaras and N.~Toumbas,
Eur. Phys. J. C \textbf{81}, no.8, 745 (2021)
doi:10.1140/epjc/s10052-021-09539-1
[arXiv:2105.11858 [hep-th]].

\bibitem{Xu:2024sjt}
S.~Xu \textit{et al.} [BLFQ],
Phys. Lett. B \textbf{867}, 139599 (2025)
doi:10.1016/j.physletb.2025.139599
[arXiv:2408.11298 [hep-ph]].

\end{thebibliography}
\end{document}